\documentclass[letterpaper,onecolumn,10pt]{quantumarticle}
\pdfoutput=1
\usepackage[english]{babel}
\usepackage[T1]{fontenc}
\usepackage{hyperref}
\usepackage[numbers,sort&compress]{natbib}
\usepackage[most]{tcolorbox}

\usepackage{graphicx}
\usepackage{multirow}
\usepackage{tabularx}
\usepackage{amsmath}
\usepackage{amssymb}
\usepackage{array}
\usepackage{amsthm}
\newtheorem{theorem}{Theorem}
\newtheorem{proposition}[theorem]{Proposition}

\usepackage{etoolbox}
\makeatletter
\patchcmd{\@caption}{\raggedright}{}{}{}
\makeatother

\newcommand{\ket}[1]{| #1 \rangle}
\newcommand{\bra}[1]{\langle #1 |}
\renewcommand{\eqref}[1]{\textsc{eq.}~(\ref{#1})}

\newcommand{\afchem}{Department of Chemistry, University of California, Berkeley, California 94720, USA}
\newcommand{\afbqic}{Berkeley Center for Quantum Information and Computation, Berkeley, California 94720, USA}
\newcommand{\inria}{Laboratoire de Physique de l’\'{E}cole Normale Sup\'{e}rieure, Inria, ENS, Mines ParisTech, Universit\'{e} PSL, Sorbonne Universit\'{e}, Paris, France}
\newcommand{\afphys}{Department of Physics, University of California, Berkeley, California 94720, USA}
\newcommand{\UGent}{Department of Electronics and Information Systems, Ghent University, Belgium}

\begin{document}

\title{Accelerated quantum Zeno dragging for ground state preparation of frustration-free Hamiltonians}

\author{Artem Mamichev}
\email{artem.mamichev@ens.psl.eu}
\affiliation{\inria}
\author{Thilo Scharnhorst}
\email{thilo@berkeley.edu}
\affiliation{\afbqic}
\affiliation{\afchem}
\affiliation{\afphys}
\author{Yipei Zhang}
\email{zyp123@berkeley.edu}
\affiliation{\afbqic}
\affiliation{\afchem}
\author{Tathagata Karmakar}
\email{tatha@berkeley.edu}
\affiliation{\afbqic}
\affiliation{\afchem}
\author{Alain Sarlette}
\email{alain.sarlette@inria.fr}
\affiliation{\inria}
\affiliation{\UGent}
\author{K. Birgitta Whaley}
\email{whaley@berkeley.edu}
\affiliation{\afbqic}
\affiliation{\afchem}

\begin{abstract}
Quantum Zeno dragging (QZD) provides a quantum computing paradigm in which a quantum state is steered toward the solution of a computational problem by progressively sharpening the resolution implied by a set of measured observables. We extend QZD here beyond classical constraint-satisfaction problems to the quantum ground-state preparation of general frustration-free Hamiltonians that also allow entangled solutions. Furthermore, we develop an ancilla-assisted accelerated QZD algorithm for frustration-free Hamiltonians that exploits spectral-gap amplification, yielding a square-root improvement over the canonical QZD time-to-solution. We achieve this acceleration with a set of measurement operators that remains frustration-free throughout the evolution, allowing gap amplification to persist along the full preparation path. The resulting end-to-end runtime scales as $\widetilde{\mathcal O}(1/\sqrt{\Delta})$, where $\Delta$ denotes the minimum spectral gap along the path. We compare this with the $\widetilde{\mathcal O}(1/\Delta_{\mathrm{QA}})$ scaling for the standard transverse-field quantum annealing (QA) path. Numerical simulations on random $3$-SAT instances indicate shorter time-to-solution for accelerated QZD on the hardest sampled cases, suggesting it may be a competitive algorithm.
\end{abstract}

\maketitle

\section{Introduction}

The quantum Zeno effect \cite{Burgarth2020quantumzenodynamics} is a remarkable phenomenon by which projective measurements, repeated every $dt$ in time, suppress Hamiltonian transitions away from a measurement eigenstate as $dt \rightarrow 0$. This implies that, when the measurement basis is varied slowly, the state should track the corresponding time-dependent eigenstate. This phenomenon, known as quantum Zeno dragging (QZD), can be harnessed for computation by encoding a problem of interest in the time-dependent measurement operators \cite{benjamin2017measurement,PhysRevLett.120.020505,lewalle2024prxq,zhang2024_ksat,zhang2026optimal}. In earlier work (\cite{BoixoKnillSomma2009}, see also \cite{subacsi2019quantum}), a similar effect was obtained by evolving a system for a random duration at each successive point along a parametrized Hamiltonian path. For large-scale systems, scalability requires the measurement operators to be local. If the operators share a common eigenstate, this state can then be followed by QZD. In the Hamiltonian setting, existence of such an eigenstate would correspond to frustration-freeness (FF), where all local energy terms can be simultaneously minimized. Classical constraint satisfaction problems were first formulated in a measurement-driven framework with projective measurements in 2017~\cite{benjamin2017measurement} and have since been studied in a QZD setting with generalized measurements, including both finite strength and the weak continuous limit~\cite{zhang2024_ksat,zhang2026optimal}. Our aim in this work is twofold: to speed up QZD-based algorithms with a gap-amplification approach and to extend their applicability beyond optimization problems to ground-state preparation of general frustration-free Hamiltonians.

The preparation of Hamiltonian ground states is a fundamental task for applications in physics and chemistry \cite{mcardle2020quantum}. Many classical optimization problems can also be reformulated as Hamiltonian ground state preparation problems in the computational basis \cite{abbas_challenges_2024}. In most cases, the Hamiltonian $H$ consists of a sum of low-order, relatively simple terms $\{ H_j \}$, each of which acts only on a few subsystems (qubits or qudits), and finding the overall ground state becomes hard when the number $n$ of subsystems grows. Even in the frustration-free case, where the ground state of $H$ is also a ground state of each $H_j$, the problem is, in general, QMA-hard~\cite{kitaev2002classical, 6686212}. Remarkably, when the $H_j$ all commute and $H$ has a normalized spectral gap of order 1, identifying the common ground state remains NP-hard in general, consistent with the fact that problems such as Boolean Satisfiability can be formulated in this setting \cite{koch_quantum_2026}.

Beyond computational applications, frustration-free ground state preparation is of interest for realizing entangled quantum many-body states and investigating their properties, which underpin the characterization of quantum phases of matter at zero temperature \cite{Affleck1987,Fannes1992,PerezGarcia2008,Schuch2010,LevinWen2005,RokhsarKivelson1988}. It is also relevant to generating quantum error-correcting codes, in particular, stabilizer codes  that are designed as the degenerate ground-state subspace (codespace) of frustration-free, commuting projector Hamiltonians~\cite{nielsen2000quantum,kitaev2003fault,kitaev2002classical}.

In Section~\ref{sec:2}, we combine and generalize two key algorithmic ingredients for ground state preparation of frustration-free systems that together quadratically improve the scaling of the time-to-solution. The first ingredient is QZD, which we have previously shown in \cite{zhang2024_ksat} can be related to a Hamiltonian path $H(\theta)$ that is continuous and frustration-free over the whole interval spanned by the interpolation parameter  $\theta \in (0,\pi/2]$, with a trivial limit for $H(\theta \rightarrow 0)$ and where $H(\pi/2)=H$ is the target Hamiltonian of the problem~\cite{zhang2026optimal}. The time-to-solution is then dominated by the spectral gap of $H(\theta)$, which for hard problem instances can become exponentially small in the total number of subsystems. The frustration-free nature of $H(\theta)$ \emph{for all $\theta$} is a remarkable property, and it unlocks the possibility of applying ancilla-assisted spectral gap amplification \cite{somma2013spectral} on $H(\theta)$. This is the second ingredient in our improved scaling for ground state preparation. 

In Section \ref{sec:2.1}, we therefore adapt the spectral gap amplification technique to the dissipative dynamics of QZD for frustration-free problems expressed in the computational basis, including classical combinatorial problems and ferromagnetic Heisenberg Hamiltonians. This yields a time-to-solution of order $\mathcal{O}(\text{poly}(n)/\sqrt{\Delta})$ for $n$ subsystems of bounded dimensions, where $\Delta$ itself depends on $n$ and is the minimum spectral gap of $H(\theta)$ over all selected $\theta$ values. In Section \ref{sec:2.2}, we generalize this construction to the preparation of a state in the ground space of \emph{any} frustration-free Hamiltonian, i.e.,~whose terms are not necessarily diagonal in the computational basis, do not necessarily commute, and which may single out an \emph{entangled} solution (as is the case~for stabilizer codes in the context of quantum error correction~\cite{SmithLeung2006}). A discussion of this performance compared to other approaches is provided in Section \ref{sec:3}. In a numerical comparison between the scaling of our algorithm and that of standard quantum annealing on 3-SAT problems, we observe that on the hardest instances, the QZD gap appears to scale better. We note that the direct measurement-based nature of QZD may have additional advantages in offering simpler opportunities for hardware implementation \cite{PhysRevA.100.032331}, compared to gate-based algorithms such as those using the Quantum Singular Value Transform \cite{keen2021quantum,Fang2026QSVT}. This suggests that QZD could be a competitive procedure on near-term devices.


\section{Problem description and new QZD algorithms} \label{sec:2}

Consider the task of finding the ground state of a positive Hamiltonian $H$  on a Hilbert space  $\mathcal{H}_N$, involving $n$ subsystems, with total dimension $N\gg 1$. Here, $N= \prod_{\ell=1}^n d_{\ell}$ where $d_{\ell}$ are the dimensions of local subsystems. The Hamiltonian is specified as $H = \sum_{j=1}^{\bar{j}} H_j$, where each term $H_j$ is positive and acts non-trivially only on a few subsystems $\ell \in S_j$, whose Hilbert space we denote $\mathcal{H}_{S_j}$. Thus, $N$ can be exponentially larger than the parameters specifying the problem, making brute-force approaches exponentially costly. A particularly interesting question in this context is whether $H$ features  a (possibly degenerate) ground state $\ket{\psi}$ satisfying $H \ket{\psi}=0$. An algorithm producing a witness to this would have to drive an $H$-independent initial state --- typically denoted $\ket{00\ldots0}$ in digital quantum algorithms or $\ket{++\ldots +}$ in quantum annealing --- towards such a ground state $\ket{\psi}$ with high probability. In general, the runtime for generating such $\ket{\psi}$ scales polynomially in $N$ and  hence exponentially in $n$, despite the fact that a positive $H$ featuring a zero-energy ground state must be \emph{frustration-free}, i.e.,   $H \ket{\psi}=0$ implies $H_j\ket{\psi}=0$ for each local term $j$.

To simplify the discussion, we shall assume here that $H_j = \Pi_j$ for each $j$, with $\Pi_j$ an orthogonal projector onto a subspace of $\mathcal{H}_{S_j}$. Concretely, the image of $\Pi_j$ corresponds to states penalized by term $j$, while the kernel of $\Pi_j$ is not penalized. This restricted structure can be obtained from the more general positive $H_j$ at a cost that depends only on the local dimension and that is therefore independent of $n$ and linear in $\bar{j}$. Specifically, given any $H_j$, it can be diagonalized in a time independent of $n$ to find $\Pi_j$, the projector onto the non-zero eigenspace. This projector formulation is standard in the literature \cite{somma2013spectral} and directly encompasses practical settings including NP-complete combinatorial problems like $k$-SAT. Accordingly, we will consider low-order polynomial contributions to the runtime --- e.g.~performing $\bar{j}$ local diagonalizations to transform $H_j$ into $\Pi_j$ --- as benign, and focus on improving the dependence on factors whose scaling with $n$ can be worse.

In \cite{zhang2026optimal}, we investigated the scheduling of Quantum Zeno Dragging (QZD) for solving $k$-SAT, using a formulation in which the $k$-SAT solution is viewed as a frustration-free Hamiltonian problem \cite{benjamin2017measurement,zhang2024_ksat}. Under the optimal QZD scheduling, the algorithm can be viewed as composed of two parts that constitute an outer and an inner loop. Given a target frustration-free Hamiltonian $H$, the \emph{outer loop} follows a path $H(\theta)$ that leads from a problem-agnostic initial Hamiltonian $H(0^+)$ to the target $H(\pi/2)=H$ and that \emph{remains frustration-free} for all $\theta \in (0,\pi/2]$. For a simpler analysis of the problem, this path can be discretized. Then, to steer the state to the target solution without explicitly knowing it, for each fixed $\theta$, the \emph{inner loop} simply has to \emph{suppress the coherences} in the basis in which $H(\theta)$ is diagonal. In other words, at each $\theta$ the inner loop projects the state onto the eigenspaces of $H(\theta)$, enabling the Zeno dragging effect to be realized as the angle $\theta$ is slowly varied. We note that when focusing on ground state preparation, only the coherences between the ground space and its orthogonal complement matter. In the current work we develop two extensions of this QZD framework for the ground state preparation of FF Hamiltonians.
\begin{enumerate}
    \item In Section \ref{sec:2.1} (inner loop speedup), we introduce a procedure that projects separately onto the ground-state subspace and onto the excited-state subspaces of an arbitrary frustration-free Hamiltonian $H$, with a runtime scaling as $\mathcal{O}(\text{poly}(n)/\sqrt{\Delta})$, where $\Delta$ is the gap between the ground space of $H$ and its first excited state. For an unstructured Hamiltonian, the runtime for eigenbasis projection is lower bounded by order $1/\Delta$. We are thus able to exploit the structure, i.e.,~the frustration-free sum of local terms, to make a square root improvement on this bound, for all the hard instances where the exponentially small $\Delta$ is the bottleneck. This procedure may be of independent interest in other contexts like Gibbs state sampling \cite{Temme2011,Chen2023Gibbs} or twirling with non-commuting FF Hamiltonians \cite{Dur2005}. Used as an inner loop of QZD, it improves the time-to-solution from $\mathcal{O}(\text{poly}(n)/\Delta)$ to $\mathcal{O}(\text{poly}(n)/\sqrt{\Delta})$, where $\Delta$ is the minimal gap of the Hamiltonian path $H(\theta)$.    
    \item In Section \ref{sec:2.2} (outer loop generalization), we extend the QZD setting of \cite{benjamin2017measurement,lewalle2024prxq,zhang2024_ksat,zhang2026optimal} to arbitrary frustration-free Hamiltonians $H$, thereby going beyond Hamiltonians that encode classical optimization problems in the computational basis. Specifically, we show how to build a path $H(\theta)$ that remains frustration-free for all $\theta$, together with an initial state featuring a large overlap with the ground space that gets Zeno dragged toward the solution. This protocol retains the core properties of QZD: the generalization can modify the polynomial dependence on $n$ and the location of the relevant gap, but retains the $1/\sqrt{\Delta}$ dependence of the time-to-solution.
\end{enumerate}

The main notation used throughout the paper is summarized in Table~\ref{tab:notation}. Note that we are working with dimensionless variables, e.g.~the eigenvalues of $H$ for a computational problem take integer values. In this context, time $t$ is expressed in units of $1/\chi$ where $\chi$ is the characteristic frequency of the physical Hamiltonian. In other words, whenever we compare time $t$ to $1/H^\alpha$ or to $1/\Delta^\alpha$ with $\alpha \neq 1$, this should be read as $t=\chi\, \hat{t}$ where $\hat{t}$ is the physical time expressed in seconds. We also recall that, although this will not be labeled explicitly, the gap $\Delta$ depends on $n$; for hard problem instances, it is actually the dominant contribution of $n$ to the runtime scaling.

\begin{table}[t]
\centering
\caption{Table of notations used in the main text and appendix. FF denotes frustration-free.}
\label{tab:notation}

\footnotesize
\setlength{\tabcolsep}{4pt}
\renewcommand{\arraystretch}{1.12}

\begin{tabularx}{\columnwidth}{
    @{}
    >{\raggedright\arraybackslash}p{0.34\columnwidth}
    >{\raggedright\arraybackslash}X
    @{}
}
\hline\hline
\textbf{Symbol} & \textbf{Meaning} \\
\hline

\multicolumn{2}{@{}l}{\textit{System and Hamiltonian}} \\[2pt]

$n,\ell$
& Number of subsystems (e.g. qubits); subsystem index \\

$d_\ell,N$
& Dimension of subsystem $\ell$ Hilbert space; total dimension
  $N=\prod_{\ell=1}^n d_\ell$ \\

$\Pi_j, H$
& Local cost projector; target Hamiltonian $H=\sum_j\Pi_j$;\\

$j,\overline{j}$
& Local cost term index; total number of terms in $H$\\

$S_j,\mathcal{H}_{S_j}$ 
& Subsystems affected non-trivially by term $j$; corresponding Hilbert space\\

\hline
\multicolumn{2}{@{}l}{\textit{Frustration-free interpolation path}} \\[2pt]

$\theta,\underline{\theta}$
& Interpolation parameter of Hamiltonian path; its initial value
\\

$d\theta$
& Interpolation step size \\

$\Pi_j(\theta),H(\theta)$
& Interpolating local projectors; resulting frustration-free Hamiltonian\\
$\mathfrak{K}_j(\theta)$, $\mathfrak{K}_j^\perp(\theta)$
& Kernel of $\Pi_j(\theta)$ and its orthogonal complement, in local Hilbert space $\mathcal{H}_{S_j}$\\

$M_\ell(\theta),M(\theta)$
& Local subsystem nonunitary map; its tensor product \\

$|\eta_\ell\rangle,|\psi_0\rangle$
& Local subsystem reference state; initial product state $\ket{\psi_0} = \otimes_\ell \ket{\eta_\ell}$\\

$|\psi_{\rm s}\rangle,|\psi_{\rm s}(\theta)\rangle$
& Target ground state; ground state of $H(\theta)$ \\

$\Delta(\theta),\Delta$
& Spectral gap at $\theta$; minimum gap along the path \\

$b$
& Dimension parameter $b=\sum_\ell(d_\ell-1) = \Theta(n)$ \\

\hline
\multicolumn{2}{@{}l}{\textit{Amplified QZD and performance}} \\[2pt]

$\tilde{H},W$
& FF Hamiltonian in Protocol A;
  gap-amplified system--ancilla Hamiltonian \\

$t_W,R_c, r$
& Evolution time under $W$; ancilla reset cost; number of runs of Protocol A  \\

$H_{\mathrm{QA}},\Delta_{\mathrm{QA}}$
& Quantum-annealing Hamiltonian;
  minimum gap along its path \\

\hline\hline
    \end{tabularx}
\end{table}


\subsection{Speeding up the inner loop}
\label{sec:2.1}

For each $\theta$, in the QZD algorithm, \emph{the role of the inner loop is simply to suppress all the coherences} between the ground state of $H(\theta)$ and its excited states: this is indeed the essential effect of a Zeno measurement. Since the spectral gap $\Delta$ of $H(\theta)$ can become very small, this simple task can become a serious bottleneck for the runtime. In this section, we improve the scaling in the spectral gap $\Delta$ compared to that of the QZD procedure used in~\cite{zhang2026optimal}. 

\subsubsection{\label{subsec_ancilla_assisted}Ancilla-assisted Zeno effect amplification}

The following analysis applies to any frustration-free $\tilde{H}$. We shall apply it later to the Hamiltonian $\tilde{H}=H(\theta)$ from the QZD outer loop. Given a frustration-free Hamiltonian 
\begin{equation}\label{eq:Hdef}
\tilde{H} = \sum_{j=1}^{\bar{j}} \Pi_j \; ,  
\end{equation}
following Ref.~\cite{somma2013spectral}, we construct a new Hamiltonian $W$ by extending the Hilbert space $\mathcal{H}_N$ with an ancilla subsystem composed of $\bar{j}+1$ orthogonal states $\ket{0},\ket{1},...\ket{\bar{j}}$. For $\tilde{H}$ given by Eq.~(\ref{eq:Hdef}) we define \begin{equation}\label{eq:LiftedW}
    W = \sum_{j=1}^{\bar{j}} \Pi_j \otimes \left(|0\rangle\langle j| + |j\rangle\langle 0| \right) \; ,
\end{equation}
such that any ground state of $\tilde{H}$ is a zero-eigenstate of $W$. Indeed, since $\tilde{H}$ is frustration-free, any ground state $\ket{\psi_{\rm s}}$ must satisfy $\Pi_j \ket{\psi_{\rm s}} = 0$ for all $j$, and hence $(\Pi_j \otimes A) (\ket{\psi_{\rm s}} \otimes \ket{a})= (\Pi_j \ket{\psi_{\rm s}}) \otimes (A\ket{a}) = 0$ for all $j$, for any operator $A$ and any state $\ket{a}$ on the ancilla subsystem. Plugging this into \eqref{eq:LiftedW} yields $W (\ket{\psi_{\rm s}} \otimes \ket{a}) = 0$ for any $\ket{a}$. Unlike $\tilde{H}$, the new Hamiltonian $W$ has both positive and negative eigenvalues, since each term $\ket{0}\bra{j}+\ket{j}\bra{0}$ has eigenvalues $\pm 1$.  
Crucially, if $\tilde{H}$ has a gap $\Delta \ll 1$, then the gap between the zero eigenspace of $W$ and its closest nonzero eigenvalues is amplified to $\sqrt{\Delta}$ \cite{somma2013spectral}. 
We note that this construction introduces an operational overhead of coupling each $\Pi_j$ to two ancilla levels, $\ket{0}$ and $\ket{j}$, where ancilla level $\ket{0}$ interacts with $\bar{j}$ different subsystems. However, since $\bar{j}$ is polynomial in $n$~\cite{sattath2016local}\footnote{When $H$ is the sum of $k$-local Hamiltonians $H_j$, there are at most $\binom{n}{k}=\mathcal{O}(n^k)$ different possible sets of interacting subsystems $S_j$, with fixed $k$. On each set $S_j$, a local analysis can reduce the number of terms to less than the dimension of the Hilbert space.}, this overhead is asymptotically outweighed by the improvement from $1/\Delta$ to $1/\sqrt{\Delta}$ for problems where the gap $\Delta$ is exponentially small in $n$.\\

Our new QZD-inspired protocol uses $W$ as the Stinespring dilation Hamiltonian of a \emph{dissipative} open quantum system on $\mathcal{H}_N$. Hence, we work with the density matrix $\rho$ on $\mathcal{H}_N$. In the QZD procedure described in the next Section, we shall apply the following protocol iteratively, in order to suppress all coherences between the unknown target subspace and its orthogonal complement as rapidly as possible.

\begin{itemize}
\begin{tcolorbox}[
  enhanced,
  breakable,
  frame hidden,
  borderline west={1pt}{0pt}{black!50},
  colback=white,
  left=8pt,
  right=0pt,
  top=4pt,
  bottom=4pt,
  boxsep=0pt
]
\item[]\textbf{Protocol A.}
\item[] 
Denote $\Gamma$ an upper bound on (the eigenvalues of) $\tilde{H}$. Note that $\Delta \leq \Gamma \leq \bar{j}$.
\item[] Consider an initial state $\rho(t_0)$ at $t_0$, and initialize a time step value $t_{W} = \pi/(3\sqrt{\Delta})$.
\item[] 
\begin{enumerate}
    \item Initialize the ancilla in $\ket{0}$ at time $t_0$.
    \item Evolve under the Hamiltonian \eqref{eq:LiftedW} for a time $t_W $, then trace out the ancilla.
    \item Halve $t_W$.
\end{enumerate}\vspace{3mm}    
   Repeat steps 1. - 3. as long as $t_W \geq \pi /(3\sqrt{\Gamma})$.
    
\end{tcolorbox}
\end{itemize}
\vspace{2mm}

We have the following convergence property.

\begin{theorem}\label{prop:1}
Consider a Hamiltonian \eqref{eq:Hdef} featuring a frustration-free ground space and with smallest non-zero eigenvalue $\Delta$. Denote by $R_c$ the time needed for resetting the ancilla of \eqref{eq:LiftedW} to $\ket{0}$. Then Protocol A preserves the population in the ground space of $\tilde{H}$, while exponentially suppressing all coherences between the ground space of $\tilde{H}$ and the space orthogonal to it, with a characteristic decay time $\;\; T_i \;<\; 2\pi/(3\sqrt{\Delta}) + (1+\log_2(\sqrt{\Gamma/\Delta})) R_c \; .$ 
\end{theorem}

\begin{proof}
We denote $t_0=0$ the starting time, $t_k$ the time after iteration $k$ of protocol A, and  $\bar{t}_W= \frac{\pi}{3\sqrt{\Delta}}$ the duration of the first evolution under $W$. As worked out in Appendix \ref{sec:appA}, the unitary evolution under $W$ can be written in the basis spanned by ancilla levels $\ket{0},\ket{1},...,\ket{\bar{j}}$:
\begin{equation}\label{eq:expiW}
    e^{-i t W} = \left(\begin{array}{cccc}
\cos(t \sqrt{\tilde{H}}) & -i \frac{\sin (t \sqrt{\tilde{H}})}{\sqrt{\tilde{H}}} \Pi_1 & \ldots & -i \frac{\sin (t \sqrt{\tilde{H}})}{\sqrt{\tilde{H}}} \Pi_{\bar{j}} \\
-i \Pi_1 \frac{\sin (t \sqrt{\tilde{H}})}{\sqrt{\tilde{H}}} & I - 2\Pi_1 \frac{\sin^2 (t\sqrt{\tilde{H}}/2)}{\tilde{H}} \Pi_1 & \ldots & -2\Pi_1 \frac{\sin^2 (t\sqrt{\tilde{H}}/2)}{\tilde{H}} \Pi_{\bar{j}}\\
\vdots & \dots & & \vdots\\
-i \Pi_{\bar{j}} \frac{\sin (t \sqrt{\tilde{H}})}{\sqrt{\tilde{H}}} & -2\Pi_{\bar{j}} \frac{\sin^2 (t\sqrt{\tilde{H}}/2)}{\tilde{H}} \Pi_1 & \ldots & I-2\Pi_{\bar{j}}\frac{\sin^2 (t\sqrt{\tilde{H}}/2)}{\tilde{H}} \Pi_{\bar{j}}
\end{array}\right)\; .
\end{equation}

Applying this unitary evolution, with $t=t_W= \bar{t}_W/2^k$, to the product state $\rho(t_k) \otimes \ket{0}\bra{0}$, and taking the partial trace over the ancilla, yields:
\begin{equation}\label{eq:StinespringFiniteTime}
    \rho(t_{k+1}) \;=\; \cos(t_W \sqrt{\tilde{H}}) \,\rho(t_k)\, \cos(t_W \sqrt{\tilde{H}})\, + \, \sum_{j=1}^{\bar{j}} \Pi_j \tfrac{\sin (t_W \sqrt{\tilde{H}})}{\sqrt{\tilde{H}}} \rho(t_k) \tfrac{\sin (t_W \sqrt{\tilde{H}})}{\sqrt{\tilde{H}}} \Pi_j \, .
\end{equation}

The proof rests on the following two observations from \eqref{eq:StinespringFiniteTime}.
\begin{itemize}
\item Consider any two states $\ket{a_1},\ket{a_2}$ belonging to the kernel of $\tilde{H}$. By frustration-freeness, they belong to the kernel of each $\Pi_j$, so we readily obtain $\bra{a_1} \rho(t_{k+1})\ket{a_2} = \bra{a_1} \rho(t_k)\ket{a_2}$.
\item Consider any unit vector $\ket{a}$ in the kernel of $\tilde{H}$, and $\ket{b}$ an eigenvector of $\tilde{H}$ with nonzero eigenvalue $\lambda_b$. We still have $\Pi_j \ket{a} = 0$ for all $j$, and therefore $\bra{b} \rho(t_{k+1})\ket{a} = \cos(t_W \sqrt{\lambda_b})\; \bra{b} \rho(t_k)\ket{a}$.
\end{itemize}
These observations imply the following dynamics under the iteration: 
\begin{itemize}
\item At the first iteration, the matrix elements $|\bra{a} \rho\ket{b}|$ are multiplied by $|\cos(\bar{t}_W \sqrt{\lambda_b})| \leq 1/2$ for all $\sqrt{\lambda_b} \in [\sqrt{\Delta}, 2 \sqrt{\Delta}]$, since the corresponding $\bar{t}_W\sqrt{\lambda_b}$ belong to the interval $[\tfrac{\pi}{3}, \tfrac{2\pi}{3}]$. The matrix elements corresponding to any other eigenvalues are multiplied by some $|\cos(\bar{t}_W \sqrt{\lambda_b})| \leq 1$.
\item Similarly, with $t_W = \bar{t}_W/2^{s-1}$ at iteration $s$, all the matrix elements $|\bra{a} \rho\ket{b}|$ with $\sqrt{\lambda_b} \in [2^{s-1}\sqrt{\Delta}\, , \; 2^{s} \sqrt{\Delta}]$ get multiplied by $|\cos(t_W \sqrt{\lambda_b})| \leq 1/2$; those corresponding to any other eigenvalues are multiplied by some $|\cos(t_W \sqrt{\lambda_b})| \leq 1$.
\item Hence, after performing the iterations up to $t_W < 2\pi/(3\sqrt{\Gamma})$, the magnitude of each matrix element $\bra{a} \rho(t_0)\ket{b}$ with $\lambda_b \in [\Delta,\, \Gamma]$ has been reduced by a factor of at least 2. This guaranteed halving of each off-diagonal matrix element defines a characteristic decay time. After this last necessary run, $t_W$ is halved to $t_W < \pi/(3\sqrt{\Gamma})$ and the algorithm stops. 
\end{itemize}

The number of iterations, and hence of ancilla resets, is the smallest integer above $\log_2(\sqrt{\Gamma/\Delta})$. The total evolution time under $W$ is  $\bar{t}_W+\bar{t}_W/2+\bar{t}_W/4+... \; < \; 2 \bar{t}_W = 2\pi/(3\sqrt{\Delta})$.
\end{proof}

It is important to note that Protocol A, on its own, does not prepare the ground space. It effectively realizes a projective measurement distinguishing the ground space from its orthogonal complement, but it does not increase the fidelity to the ground state by any amount. Section~\ref{sec:2.2} will then use this in an outer loop that does prepare the ground space.\\ 

Theorem \ref{prop:1} may be of independent interest for other tasks where projecting onto the eigenbasis of $\tilde{H}$ in a characteristic time that scales as the inverse square root of the gap of $\tilde{H}$, would be relevant. In \cite{keen2021quantum,Fang2026QSVT}, a scaling comparable to Theorem \ref{prop:1} is achieved with a more sophisticated construction, based on the quantum singular value transform (QSVT) with a block-encoding. In contrast to such a unitary construction, we envision instead an analog physical implementation of $e^{-i t W}$ in quantum simulators, using local interactions interspersed with ancilla resets, in the same spirit as in reservoir engineering \cite{poyatos1996quantum,lloyd2001engineering,verstraete2009quantum,sarlette2011stabilization,johnson2017exact,roy2020measurement,campagne2020quantum}. If implemented digitally, an order-$p$ Trotter-Suzuki formula would approximate \eqref{eq:expiW} with accuracy $\epsilon$ and complexity $\mathcal{O}(\frac{(\bar{j}T)^{1+1/p}}{\epsilon^{1/p}})$, see e.g.~\cite[Equation (18)]{Childs2021Trotter}. Physically implementing the dilated Hamiltonian $W$ is conceptually simpler and may be more readily combined with error correction and other hardware considerations, or investigated for further optimization. 
Another possible implementation would be through phase randomization as proposed in \cite{BoixoKnillSomma2009}, i.e.,~running the dilated Hamiltonian $W$ for a random time and averaging to effectively obtain the associated dissipative dynamics.

Turning this into an accelerated ground state preparation algorithm requires building a path where $H(\theta)$ remains frustration-free for all $\theta$. The QZD algorithm introduced previously for solving $k$-SAT problems introduces a Hamiltonian that accomplishes this \cite{benjamin2017measurement,lewalle2024prxq,zhang2026optimal}. We now briefly recall this setting, which is also sped up by our new inner loop. Section \ref{sec:2.2} will generalize this construction to arbitrary local projectors $H_j$. 

\subsubsection{Accelerated QZD for classical combinatorial problems}
\label{ssec:classicalH}

Previously, QZD has been implemented for solving classical combinatorial problems, i.e.,~with all $H_j$ diagonal in the computational basis~\cite{zhang2024_ksat,zhang2026optimal}. That approach relies on associating $\theta$-dependent projectors to the constraints, in an efficient local way.  Although refs.~\cite{zhang2024_ksat, zhang2026optimal} examine measurement-driven dissipative protocols and do not explicitly mention any underlying FF Hamiltonian, the construction therein constitutes a perfect match to the current framework.

In the projective measurement-driven QZD approach to solving problems on an $n$-bit string, the logical $0$ and $1$ are encoded in $\theta$-dependent states $\ket{0_\theta}$ and $\ket{1_\theta}$ on each qubit, with $\theta$ varied slowly in time \cite{benjamin2017measurement}. The central idea is to start from the degenerate encoding
$\ket{0_{\theta=0}}=\ket{1_{\theta=0}}$, such that assigning $0$ or $1$ initially carries no information about the problem instance. As $\theta$ increases, the basis states separate, e.g.:
\begin{eqnarray} \label{eq: theta_basis}
    \ket{0_\theta} &=& \cos(\tfrac{\pi}{4} -\tfrac{\theta}{2}) \ket{0}+\sin(\tfrac{\pi}{4} -\tfrac{\theta}{2}) \ket{1} \; , \\ \nonumber
    \ket{1_\theta} &=& \cos(\tfrac{\pi}{4} +\tfrac{\theta}{2}) \ket{0}+\sin(\tfrac{\pi}{4} +\tfrac{\theta}{2}) \ket{1} \; ,
\end{eqnarray}
until at $\theta=\pi/2$ they become orthogonal and coincide with the computational basis, in which the logical bitstring can be read out.

To construct the frustration-free Hamiltonian path $H(\theta) = \sum_j \Pi_j(\theta)$, we introduce the corresponding orthogonal states:
\begin{eqnarray} \label{eq: theta_basisb}
    \ket{0^{\perp}_{\theta}} &=& \cos(\tfrac{\pi}{4} -\tfrac{\theta}{2}) \ket{1}-\sin(\tfrac{\pi}{4} -\tfrac{\theta}{2}) \ket{0} \;\\ \nonumber
    \ket{1^{\perp}_{\theta}} &=& \cos(\tfrac{\pi}{4} +\tfrac{\theta}{2}) \ket{1}-\sin(\tfrac{\pi}{4} +\tfrac{\theta}{2}) \ket{0} \; ,
\end{eqnarray}
satisfying $\langle 0^{\perp}_{\theta}\vert 0_{\theta} \rangle = \langle 1^{\perp}_{\theta}\vert 1_{\theta} \rangle = 0$ for all $\theta$. For each classical $\Pi_j$ penalizing a particular combination of bit values, we define $\Pi_j(\theta)$ by replacing each penalized 0 by $\ket{1_\theta^\perp}$ and each penalized 1 by $\ket{0_\theta^\perp}$. At $\theta=\pi/2$, this indeed amounts to penalizing $0$ as $\ket{0}$ and $1$ as $\ket{1}$, and we write $\Pi_j = \Pi_j(\pi/2)$. For example, if 
$$\Pi_j = \mathbf{I}_{j_-} \otimes (\ket{001}\bra{001}+\ket{011}\bra{011}) \otimes \mathbf{I}_{j_+} \; ,$$ which penalizes all bitstrings containing $001$ or $011$ at this particular location, then: 
\begin{equation}\label{eq:rank2compex}
\Pi_j(\theta) = \mathbf{I}_{j_-} \otimes (\ket{1^{\perp}_{\theta}1^{\perp}_{\theta}0^{\perp}_{\theta}}\bra{1^{\perp}_{\theta}1^{\perp}_{\theta}0^{\perp}_{\theta}}+\ket{1^{\perp}_{\theta}0^{\perp}_{\theta}0^{\perp}_{\theta}}\bra{1^{\perp}_{\theta}0^{\perp}_{\theta}0^{\perp}_{\theta}}) \otimes \mathbf{I}_{j_+} \; ,
\end{equation}
where $\mathbf{I}_{j_-}$ and $\mathbf{I}_{j_+}$ denote identity operators on the qubits to the left and right of the penalized substring. This construction ensures that, for all $\theta$:
\begin{itemize}
\item A state corresponding to an unpenalized bitstring lies in the kernel of $\Pi_j(\theta)$ and is thus not penalized. In the example above, for instance, $\Pi_j(\theta)\ket{... 1_{\theta}0_{\theta}1_{\theta} ...}= 0$, thanks to $\langle 1^{\perp}_{\theta}\ket{1_\theta} = 0$ on the first of the three qubits.
\item A component along the penalized bitstring(s) gets positive energy under $H(\theta)$. In the example above, for instance, $\bra{...001..._{\theta}} \Pi_j(\theta)\ket{...001..._\theta} = \sin^6(\theta)$ from the first term.
\item As a consequence, if the combinatorial problem admits the solution $\psi_{\rm s}$, i.e., the bitstring $\psi_{\rm s}$ satisfies $\Pi_j\, \ket{\psi_{\rm s}}=0$ for all $j$, then $\Pi_j(\theta)\; \ket{\psi_{\rm s}(\theta)} = 0$ for all $j$ and all $\theta$, where $\ket{\psi_{\rm s}(\theta)}$ is obtained by replacing each bit value 0 or 1 by the corresponding $\ket{0_{\theta}}$ or $\ket{1_{\theta}}$. This ensures that $H(\theta)$ remains frustration-free for all $\theta$. Conversely, $H(\theta)$ is strictly positive on the subspace spanned by the states $\ket{\psi(\theta)}$ associated to non-solution bitstrings $\psi$, for all $\theta>0$.\\
\end{itemize}
As $\theta$ tends to 0, each penalized substring e.g.~$\ket{1^{\perp}_{\theta}1^{\perp}_{\theta}0^{\perp}_{\theta}}$ tends to $\ket{---}$, and each $\ket{\psi_{\rm s}(\theta)}$ tends to $\ket{++...+}$, independently of the problem instance. Therefore, starting with $0<\underline{\theta} \ll 1$ sufficiently small and the problem-independent initial state $\ket{++...+}$, ensures a big overlap with the 0-eigenspace of $H(\underline{\theta})$, if it exists. The state would then be dragged along this ground space, as $\theta$ slowly increases, by the QZD procedure  defined in \cite{benjamin2017measurement,zhang2024_ksat,zhang2026optimal}. Indeed, in hindsight, QZD can be viewed simply as measuring
\begin{equation}\label{eq:Hoftheta}
H(\theta) = \sum_{j=1}^{\bar{j}} \Pi_j(\theta)
\end{equation}
for increasing values of $\theta$. As shown in~\cite{zhang2026optimal}, and earlier in a different form in \cite{BoixoKnillSomma2009}, the critical Zeno mechanism is to suppress all coherences between the ground space of $H(\theta)$ and its orthogonal complement before incrementing $\theta$. This is precisely the task solved by Protocol A, now in an accelerated way. The quantum Zeno effect then ensures efficient dragging as long as the eigenstates of $H(\theta)$ for consecutive $\theta$ values have a lower-bounded overlap. For any computational problem over $n$ bits, this is ensured with $\theta \leq 1/n$, leading to a linear number of increments (see e.g.~the quantum detectability lemma). We therefore have the following result.

\begin{theorem}\label{Prop:2}
    Let \eqref{eq:Hdef} encode a problem in the computational basis that has at least one frustration-free ground state. Consider $H(\theta)$ as defined above and the initial state $\rho(0) = \ket{++...+}\bra{++...+}$. Apply Protocol A iteratively with $\tilde{H}=H(\theta)$, starting with $\theta=\underline{\theta} \sim 1/\sqrt{n}$ and incrementing $\theta$ by $1/n$ until reaching $\theta=\pi/2$. Then the total runtime is of order $\tilde{\mathcal{O}}\Big(n/\sqrt{\Delta}\Big)$, and the final state has order 1 fidelity with a frustration-free ground state of $H$, where $\Delta = \min_{\theta \in [\underline{\theta},\pi/2]} \, \Delta(\theta)$.
\end{theorem}
\begin{proof}
    For each $\theta$, we replace the QZD procedure analyzed in \cite{zhang2026optimal} by the faster Protocol A. The scheduling of the outer loop and the analysis of fidelity-to-solution remain strictly the same as in \cite{zhang2026optimal}; only the time required for the inner loop changes thanks to Protocol A, replacing $1/\Delta$ by $1/\sqrt{\Delta}$.

    The proof for the generalized setting follows the same lines. The interested reader can find more details in the proof of Theorem \ref{prop:6} in Appendix \ref{app_thm3prf} of the present paper.
\end{proof}\vspace{3mm}

We note further that the gap $\Delta(\theta)$ seems to be monotonically increasing, such that its minimum is reached for the known value at the initial value of the interpolation parameter $\theta=\underline{\theta}$. We have not been able to prove this though; see Appendix \ref{sec:app_monotonicity}.\\


\subsection{Generalizing the outer loop} \label{sec:2.2}

The algorithm in Section~\ref{sec:2.1} above can be generalized from classical combinatorial problems to target Hamiltonians whose final projectors $\Pi_j$ are not necessarily diagonal in the computational basis, nor restricted 
to commuting terms, and may be acting on qudits. More precisely, we assume that each $\Pi_j$ acts nontrivially only on a finite subset of subsystems, but is otherwise arbitrary; for our results to have practical meaning, we will also assume that the subsystem dimensions $d_{\ell}$ are uniformly bounded. 

Our strategy to construct the angle-dependent set of projectors $\Pi_j(\theta)$ for this general case is to deform the basis for the Hilbert space of each subsystem $\ell$ with a non-unitary basis deformation matrix 
\begin{equation}\label{eq:genMj}
M_{\ell}(\theta) = \sqrt{2}\left(\cos\tfrac{\theta}{2} \ket{\eta_\ell}\bra{\eta_\ell} \;+\; \sin\tfrac{\theta}{2}(\mathbf{I}_\ell - \ket{\eta_\ell}\bra{\eta_\ell}) \right) \; ,
\end{equation}
for some particular unit vector $\ket{\eta_\ell}$. The intuition for this choice is that by taking $\ket{\eta_\ell}= \ket{+}$ for a qubit and hence $\mathbf{I}_\ell - \ket{\eta_\ell}\bra{\eta_\ell} = \ket{-}\bra{-}$, we get 
\begin{equation}\label{eq:Mj_forqubits}
M_\ell(\theta) \;\;= \;\;\sqrt{2}\left(\cos\tfrac{\theta}{2}\ket{+}\bra{+} \; + \;\sin\tfrac{\theta}{2}\ket{-}\bra{-} \right)\;\; = \;\; \left(\ket{0_\theta}\bra{0} + \ket{1_\theta}\bra{1}\right) \;,
\end{equation}
which is the basis deformation used in Section \ref{ssec:classicalH}. For the general case, we have the following properties:
\begin{enumerate}
    \item $M_\ell(\theta)$ depends smoothly on $\theta \in (0,\pi/2]$ and is invertible in this range.
    \item $M_\ell(\pi/2) = \mathbf{I}_\ell$, implying no basis deformation with respect to the original problem setting.
    \item $M_\ell(\theta \ll 1)$ is dominated by $ \ket{\eta_\ell}\bra{\eta_\ell}$, implying that a large part of the states in $\mathcal{H}$ is mapped to a small neighborhood of the state $\ket{\psi_0} := \otimes_\ell \ket{\eta_\ell}$. In particular, we can hope that ground states of $H$ would be mapped through $M(\theta) = \otimes_\ell \,M_\ell(\theta)$ to states close to this $\ket{\psi_0}$. 
\end{enumerate}
Construction of the projectors underlying the QZD algorithm then follows with a similar logic as for the classical computational problems in Section~\ref{sec:2.1}. 
Specifically, on the target Hamiltonian, we denote $\mathfrak{K}_j$ as the kernel of $\Pi_j$, restricted to the Hilbert space $\mathcal{H}_{\mathcal{S}_j}$ of the subsystems on which $\Pi_j$ acts non-trivially. For $\theta \in (0,\pi/2]$ we define the intended kernel $\mathfrak{K}_j(\theta) = \{M_j(\theta) \ket{v} : \ket{v} \in \mathfrak{K}_j\}$, with $M_j(\theta) = \otimes_{\ell \in \mathcal{S}_j} M_\ell(\theta)$. We then define $\Pi_j(\theta,\eta)$ as the orthogonal projector onto the corresponding penalized subspace $\mathfrak{K}^\perp_j(\theta)$, that is orthogonal to the intended kernel, i.e.:
\begin{equation}\label{eq:projector_general}
\Pi_j(\theta,\eta) = \big(\mathbf{I}_{\mathcal{S}_j}-{\rm Proj}\{\otimes_{\ell \in \mathcal{S}_j} M_\ell(\theta)\ket{v} : \ket{v} \in \mathfrak{K}_j\}\big) \otimes \mathbf{I_{\notin\mathcal{S}_j}} \; .
\end{equation}

\noindent \textbf{Remark:} When $\text{rank}(\Pi_j)>1$, for a problem expressed in the computational basis, the above definition differs from the definition in \eqref{eq:rank2compex} of Section \ref{ssec:classicalH}. Indeed, the expression in \eqref{eq:rank2compex} is not itself a projector, but rather a sum of rank-one projectors that are not mutually orthogonal. For computational basis problems, there is a canonical way to separate each projector into rank-one projectors. However, in the generalized setting, there is a priori no such canonical choice, motivating our different definition above. In contrast to the projector for a problem expressed in the computational basis, the projector in Eq.~(\ref{eq:projector_general}) has a tendency to give a larger gap $\Delta(\theta)$. For a $k$-local computational basis problem one can also show that the gap with Eq.~(\ref{eq:projector_general}) can never be less than $1/2^k$ times the gap achieved in Section \ref{ssec:classicalH}.\\

In Appendix \ref{sec:appA}, we prove that this construction leads to the generalized Hamiltonian $H(\theta,\eta) = \sum_{j=1}^{\bar{j}} \Pi_j(\theta,\eta)$ being frustration-free for all $\theta$, faithfully representing the original problem for all values $\theta>0$. We also prove that, for $\underline{\theta}$ sufficiently small, the state $\ket{\psi_0} = \otimes_{\ell} \ket{\eta_\ell}$ defined by randomly selected $\ket{\eta_\ell}$ will have a significant overlap with the kernel of $H(\underline{\theta},\eta)$, with probability of order 1. With these elements in place, we can now follow the QZD algorithm for classical computational problems that was summarized in Section~\ref{sec:2.1}, to obtain the result summarized in Theorem \ref{prop:6} below.\vspace{3mm} 

\begin{theorem}\label{prop:6}
    Consider the following procedure to generate the ground state of a frustration-free Hamiltonian $H = \sum_{j=1}^{\bar{j}} \Pi_j$ acting quasi-locally on $n$ subsystems.
    \begin{enumerate}        
    \item[(i)] Select a uniformly random state $\ket{\eta_\ell}$ for each subsystem $\ell$ and initialize $\ket{\psi_0} = \otimes_\ell\; \ket{\eta_\ell}$
    \item[(ii)] [outer loop] Define $H(\theta,\eta) = \sum_{j=1}^{\bar{j}} \Pi_j(\theta,\eta)$, with $\Pi_j(\theta,\eta)$ defined via $M_\ell(\theta)$ as explained above. Let $\theta$ run from $\theta_0=\underline{\theta} = \mathcal{O}(\tfrac{1}{\sqrt{b\log_2 b}})$ up to $\theta_T \simeq \pi/2$ in discrete steps $d\theta = \mathcal{O}(\tfrac{1}{n^2 \,b \,\log_2 b})$, where $b=\sum_{\ell=1}^n (d_\ell-1)$. 
    \item[(iii)] [inner loop] For each value $\theta_t$ of $\theta$, apply $r \geq \log_2(Cn/\underline{\theta})$ runs of Protocol A on $\tilde{H} = H(\theta_t,\eta)$, for a sufficiently large constant $C$.
    \end{enumerate}
    Then, with probability of order 1, the state obtained at the end of this procedure has fidelity of order 1 to a ground state $\ket{\psi_{\rm s}}$ of $H$. The total runtime is of order $\tilde{\mathcal{O}}\Big( n^2 b \,/\,\sqrt{\Delta}\Big)$, where $\Delta = \min_{\theta \in [\underline{\theta},\pi/2]} \, \Delta(\theta)$.
\end{theorem}\vspace{3mm}

This runtime scaling differs in several respects from that derived in Theorem~\ref{Prop:2} for problems that can be expressed in the computational basis. These differences are listed below.
\begin{itemize}
    \item The factor $b$, which boils down to $n$ for qubits and comes from $d\theta$, arises from suboptimal bounds in our analysis with random $\ket{\eta_\ell}$; it might be removed, but it only contributes a low-order polynomial overhead.
    \item The factor $n^2$, coming from $d\theta \sim 1/n^2$, is a fundamental difference compared to the factor $n$ that comes from $d\theta \sim 1/n$ for the  classical combinatorial problems and frustration-free Hamiltonians expressible in the computational basis. This difference is inherent to the fact that in the generalized case, the solution can be an \emph{entangled state}. Indeed, when applying arbitrary local unitary rotations, each by an angle $d\theta \leq 1/n$ on the Bloch sphere, a separable $n$-qubit state $\ket{\phi}$ can only move to $\ket{\phi'}$ satisfying $|\langle \phi'| \phi\rangle| = \cos(\, d\theta/2)^n \gtrsim \cos(\sqrt{n}\, d\theta)$. In contrast, an entangled state such as $\ket{\phi} = \tfrac{1}{\sqrt{2}}(\ket{00...0}+\ket{11...1})$ can move under  local $\sigma_z$ rotations of all $n$ qubits to $\ket{\phi'} = \tfrac{1}{\sqrt{2}}(\ket{00...0}+e^{i(n\, d\theta)}\ket{11...1})$, corresponding to $|\langle \phi'| \phi\rangle| = \cos(n \, d\theta/2)$. This sensitivity is exploited in quantum-enhanced sensing \cite{bollinger1996optimal, degen2017quantum}. In the present application, this implies that the kernel state $\ket{\psi_{\rm s}(\theta)}$ may vary faster with $\theta$, requiring the algorithm to slow down. Nevertheless, it only contributes a low-order polynomial overhead.
    \item The random choice of $\ket{\eta_\ell}$, and the related scaling of $\underline{\theta}$ and $d\theta$ assume that we have no prior insight at all about the solution. If, thanks to some computationally affordable local analysis, the state $\ket{\eta_\ell}$ can be chosen closer to the final solution, then we may be able to sweep over $\theta$ significantly faster. For classical combinatorial problems with an unknown solution state $\ket{0}$ or $\ket{1}$ on each qubit, the choice of starting on the equator of the Bloch sphere maintains equal and good chances to converge to the solution. For general frustration-free Hamiltonians, there may be relevant scenarios where better initializations can be identified.
    \item The scaling of the gap $\Delta(\theta)$ with $n$ is still an open question. In particular, how the choice of $\ket{\eta_\ell}$ impacts $\Delta(\theta)$, and its possible correlation with the other ingredients of the algorithm, need further investigation. We do know,  as proven in Proposition \ref{prop:3}, that the gap can never exactly close for any $\theta>0$. However, unlike for the classical combinatorial problems, in this generalized frustration-free Hamiltonian setting the gap does not necessarily increase monotonically with $\theta$, nor does it appear to necessarily close as $\theta$ tends to 0; see Appendix \ref{sec:app_monotonicity}.
\end{itemize}

\subsection{Flexibility and Ease of implementation}\label{sec:2.3}

The protocol proposed above for accelerated preparation of ground states of FF Hamiltonians is flexible with regard to the choices of several parameters. 

Firstly, in the inner loop, the intervals attributed to successive values of $t_W$ can be chosen to overlap. For example, one may divide $t_W$ at every iteration by any value $\beta<2$ that is also lower-bounded by some $\underline{\beta}>1$. Furthermore, $t_W$ requires no fine-tuning. If the gap $\Delta$ is unknown (the usual case), then $\bar{t}_W$ can be chosen based on a known lower bound $\tilde{\Delta}$, and the runtime will then just scale with $\tilde{\Delta}$ replacing $\Delta$. Alternatively, the whole procedure can be run first with a highly optimistic guess $\tilde{\Delta}_1$. According to the problem definition, we can efficiently check whether this run has succeeded in preparing a state in the kernel of $H$ by acting on it with each $\Pi_j$. If unsuccessful, the entire procedure is repeated with the choice $\tilde{\Delta}_2 = \tilde{\Delta}_1 / 4$. We can repeat this procedure until a solution is found with some $\tilde{\Delta}_s$. According to Theorem~\ref{prop:1}, the total runtime will be no larger than twice the time needed if we had guessed the good spectral gap $\tilde{\Delta}_s$ right away, up to the ancilla resets which scale logarithmically in $1/\Delta$.

The dynamics of \eqref{eq:StinespringFiniteTime} involve a logarithmic number of ancilla resets --- which are usually not a bottleneck --- as well as the evolution under \eqref{eq:expiW}, using the Hamiltonian $W$ defined in \eqref{eq:LiftedW}. The required interaction of the target system with the ancilla can be realized in several ways \cite{somma2013spectral}. The procedure requires only the selection of $\bar{j}+1$ orthonormal levels inside some arbitrary ancilla system, with level $\ket{0}$ included in all $\Pi_j$. Other than reset, no other individual operations are required on this ancilla system. The interaction with each $\Pi_j$ needs no fine-tuning either: if we were to work with a Hamiltonian $H = \sum_j c_j \; \Pi_j \otimes (\ket{j}\bra{0}+\ket{0}\bra{j})$ characterized by positive scalars $c_j \neq 1$ unlike the unit coefficients in \eqref{eq:LiftedW}, this impacts nothing other than the spectral gap. We note that introducing the ancilla may result in a polynomial overhead in the runtime of the protocol due to the need to implement the Stinespring dilation Hamiltonian \eqref{eq:LiftedW} rather than \eqref{eq:Hdef}.

Another flexibility in implementation is found in the outer loop, where the increments $d\theta$ need not be equal throughout the evolution. This setting was chosen here for a more compact analysis, but we note that further (polynomial) speedups may be possible by using adaptive increments. Furthermore, the $\theta$ increments at a given point in the evolution do not have to be equal for all subsystems. However, to ensure that $H(\theta)$ remains frustration-free, subsystem $\ell$ does have to appear with the same $M_\ell(\theta)$-based definition in all of the projectors $\Pi_j(\theta)$ in which it participates. In the generalization to arbitrary projectors $\Pi_j$, the random choice of $\{ \ket{\eta_\ell} \}$ requires only sampling from a distribution that is bounded from below by a constant multiple of the uniform distribution.


\section{Discussion of performance}
\label{sec:3}

\begin{table}[b!] 
\centering
\caption{
Runtime upper bounds for ground-state preparation of frustration-free target Hamiltonian $H$ using different paths and traversal mechanisms.
}
\label{tab:gap-scaling}

\setlength{\tabcolsep}{2pt}

\begin{tabular}{
    @{}
    >{\raggedright\arraybackslash}m{0.30\linewidth}
    >{\centering\arraybackslash}m{0.27\linewidth}
    >{\centering\arraybackslash}m{0.13\linewidth}
    @{}>{\raggedleft\arraybackslash}m{2em}@{}
    >{\raggedright\arraybackslash}m{0.20\linewidth}
    @{}
}
\hline\hline

\textbf{Traversal mechanism}
&
\textbf{General path}
&
\multicolumn{3}{c}{\textbf{Frustration-Free path}}

\\
\hline


\parbox[c][1.05cm][c]{\linewidth}{
    \raggedright
    Adiabatic Hamiltonian
}
&
\parbox[c][1.05cm][c]{\linewidth}{
    \centering
    \raisebox{0pt}[1.8em][1.0em]{%
        $\displaystyle
        \widetilde{\mathcal O}\!\left(
            \frac{1}{\Delta_{\mathrm{QA}}^2}
        \right)$%
    }
}
&
\parbox[c][1.05cm][c]{\linewidth}{
    \centering
    \raisebox{0pt}[1.8em][1.0em]{%
        $\displaystyle
        \widetilde{\mathcal O}\!\left(
            \frac{1}{(\sqrt{\Delta})^2}
        \right)$%
    }
}
& \raisebox{-0.6em}{$\leftarrow$} & \multirow{2}{2.6cm}[-0.2cm]{\fbox{\begin{tabular}{l} \textbf{Enabled by}\\$\phantom{i}$\textbf{our }$H(\theta)$ \textbf{of }\\$\phantom{i}$\textbf{\eqref{eq:Hoftheta}}\end{tabular}}}
\\


\parbox[c][1.05cm][c]{\linewidth}{
    \raggedright
    Phase randomization~\cite{BoixoKnillSomma2009}
}
&
\parbox[c][1.05cm][c]{\linewidth}{
    \centering
    \raisebox{0pt}[1.8em][1.0em]{%
        $\displaystyle
        \widetilde{\mathcal O}\!\left(
            \frac{L_{\rm QA}^2}{\Delta_{\rm QA}}
        \right)$%
    }
}
&
\parbox[c][1.05cm][c]{\linewidth}{
    \centering
    \raisebox{0pt}[1.8em][1.0em]{%
        $\displaystyle
        \widetilde{\mathcal O}\!\left(
            \frac{1}{\sqrt{\Delta}}
        \right)$%
    }
}
& \raisebox{-0.6em}{$\leftarrow$}
\\


\parbox[c][1.05cm][c]{\linewidth}{
    \raggedright
    Canonical QZD~\cite{zhang2026optimal}
}
&
\parbox[c][1.05cm][c]{\linewidth}{
    \centering
    \textemdash
}
&
\parbox[c][1.05cm][c]{\linewidth}{
    \centering
    \raisebox{0pt}[1.8em][1.0em]{%
        $\displaystyle
        \widetilde{\mathcal O}\!\left(
            \frac{1}{\Delta}
        \right)$%
    }
}
&
\\


\parbox[c][1.35cm][c]{\linewidth}{
    \raggedright
    \begin{tabular}{@{}l@{}}
    Dissipative QZD (Protocol A)
    \end{tabular}
}
&
\parbox[c][1.35cm][c]{\linewidth}{
    \centering
    \textemdash
}
&
\parbox[c][1.35cm][c]{\linewidth}{
    \centering
    $\displaystyle
    \widetilde{\mathcal O}\!\left(
        \frac{1}{\sqrt{\Delta}}
    \right)$
}
& \raisebox{-0.6em}{$\leftarrow$} &
\raisebox{-0.65em}{\fbox{$\phantom{i}$\textbf{This work}}}

\\[0.15em]

\hline\hline
\end{tabular}
\end{table}

Our QZD-like approach to solving for ground states of FF Hamiltonians can be viewed as a member of the class of so-called \emph{eigenpath traversal algorithms}, which design a Hamiltonian path $H(\theta)$ from a trivially characterized $H(0^+)$ to the target $H(\theta_f)=H$ with a gradual change of $\theta$~\cite{BoixoKnillSomma2009, boixo2010fast, Chiang2014Eigenpath, AlbashLidar2018, cunningham2024eigenpath}. Here $\theta$ should be considered as a general interpolation parameter that does not necessarily express an angle. 
Traversal is implemented as a physical mechanism, the aim of which is to drag the state along an eigenstate $\ket{\psi_{\rm s}(\theta)}$ of $H(\theta)$. This can be done either by slowly varying $\theta$ continuously, or by incrementing $\theta$ in discrete steps at which a Hamiltonian is implemented together with phase randomization~\cite{BoixoKnillSomma2009,cunningham2024eigenpath} or measurements are imposed to enable Zeno-dragging of quantum states as in this work. Runtime estimates for different paths and traversal mechanisms, including those from this work, are listed in Table~\ref{tab:gap-scaling}. In the following, we summarize and compare the properties and advantages of each entry in columns 2 and 3 of the table,
denoting entries in column 2 as `left entries' and entries in column 3 as `right entries'.

\begin{itemize}
\item \emph{first left entry}: Historically, the most well-known eigenpath traversal algorithm is quantum annealing (QA), also known as adiabatic Hamiltonian evolution, which has been most prominently applied to the solution of classical Ising-type problems. Its standard transverse-field path \cite{Farhi2001, AlbashLidar2018} is defined by
\begin{equation}
    H_{\mathrm{QA}}(\theta) = (1-\theta)\sum_{\ell=1}^{n}\bigl(\ket{-}\bra{-}\bigr)^{(\ell)} + \theta\, H, \qquad \theta\in[0,1] \, ,
\label{eq:QA_interpolation}
\end{equation}
with the same initialization $\ket{\psi_0}=\ket{++...+}$ as QZD on classical problems. The state $\ket{\psi_0}$ is an eigenstate of $H_{\rm QA}(0)$ and by letting the system evolve under $H_{\rm QA}(\theta)$, with $\theta$ slowly changing, the state $\ket{\psi_t}$ approximately follows the instantaneous eigenstate of $H_{\rm QA}(t)$ until reaching the target eigenstate of $H_{\rm QA}(1)=H$. General rigorous runtime upper bounds for this procedure are of order $1/\Delta_{\rm QA}^2$ \cite{ElgartHagedorn2012}, where $\Delta_{\rm QA}$ is the minimum gap of $H_{\rm QA}(\theta)$ over the range $\theta \in [0,1]$.

\item \emph{second left entry:} Replacing coherent adiabatic following with Hamiltonian phase randomization \cite{BoixoKnillSomma2009} effectively suppresses coherences between the tracked eigenstate and its orthogonal complement, implementing a mechanism akin to QZD. 
This was shown to improve the runtime upper bound to $\widetilde{\mathcal{O}}(L^2_{\rm QA}/\Delta_{\rm QA})$, where $L_{\rm QA}$ is the length of the path followed by the ground state as a function of $\theta$. 
This length is difficult to bound tightly in general. For linear interpolations such as $H_{\rm QA}$ of \eqref{eq:QA_interpolation}, the best known general upper-bound scaling is $L_{\text{QA}}=\mathcal{O}\!\left(1/\sqrt{\Delta_{\rm QA}}\right)$  \cite{Chiang2014Eigenpath}, which leads to the same bound as standard QA; those references also note that the scaling estimate of $L_{\rm QA}$ could be significantly improved depending on the problem setting.

\item \emph{first and second right entries:} In \cite{somma2013spectral}, it was shown quite generally for suitable black box models that when $H(\theta)$ is frustration-free for all $\theta$ along its path, a new ancilla-assisted Hamiltonian of the form of $W(\theta)$ defined by \eqref{eq:LiftedW} amplifies a small normalized gap from order $\Delta$ to order $\sqrt{\Delta}$. Implementing either adiabatic Hamiltonian tracking or phase randomization with such $W(\theta)$ instead of with $H(\theta)$ would thus improve the scaling of both of these accordingly. However, this gap amplification cannot be applied to $H_{\rm QA}$, \eqref{eq:QA_interpolation}, which is in general not frustration-free except at its extreme points $\theta=0$ and $\theta=1$. In this work, we have proved that the QZD Hamiltonian $H(\theta)$ defined in \eqref{eq:Hoftheta} is frustration-free for all $\theta$ and thus does now enable this improved scaling, albeit with $\Delta$ now being the gap of a different parent Hamiltonian. As a side benefit, we are also able to bound the length $L$ of the path followed by the solution state as a function of $\theta$, by a lower-order polynomial in the number of subsystems (i.e., qubits or qudits) $n$. Thus, we can ignore $L$'s contribution when examining the gap dependence of the runtime.

\item \emph{third right entry:} The QZD approach, as analyzed in ~\cite{zhang2026optimal}, is automatically related to a frustration-free path; hence the table features no corresponding left entry. Applying Zeno dynamics (with $H(\theta)$) instead of adiabatic Hamiltonian tracking improves the runtime upper bound from $1/\Delta^2$ to $1/\Delta$~\cite{zhang2026optimal}, with a mechanism similar to phase randomization.
\item \emph{last right entry:} For the same reason that the QZD protocol is directly related to a frustration-free positive Hamiltonian, it cannot be applied verbatim to the gap-amplified $W(\theta)$ instead of $H(\theta)$. The present paper shows how $W(\theta)$ can be successfully used in a QZD-inspired approach, and finally achieves ground state preparation in $\mathcal{O}(1/\sqrt{\Delta})$.
\end{itemize}

The final task in our performance assessment is to compare the gap $\Delta$ of the QZD Hamiltonian $H$, \eqref{eq:Hoftheta}, with the gap $\Delta_{\rm QA}$ of the typical QA Hamiltonian in \eqref{eq:QA_interpolation}. Since analytic evaluation of these gaps is notoriously difficult, we perform a numerical investigation instead. Given the scalings reported in columns 2 and 3 of Table~\ref{tab:gap-scaling} and acknowledging that $L_{\rm QA}$ of order 1 is not uncommon, we shall compare $\sqrt{\Delta(\theta)}$ and $\Delta_{\mathrm{QA}}(\theta)$, minimized along their respective range of $\theta$ values, since these are the factors determining the scaling along a frustration-free path. 

\begin{figure}[h!]
    \centering
    \includegraphics[width=0.7\columnwidth]{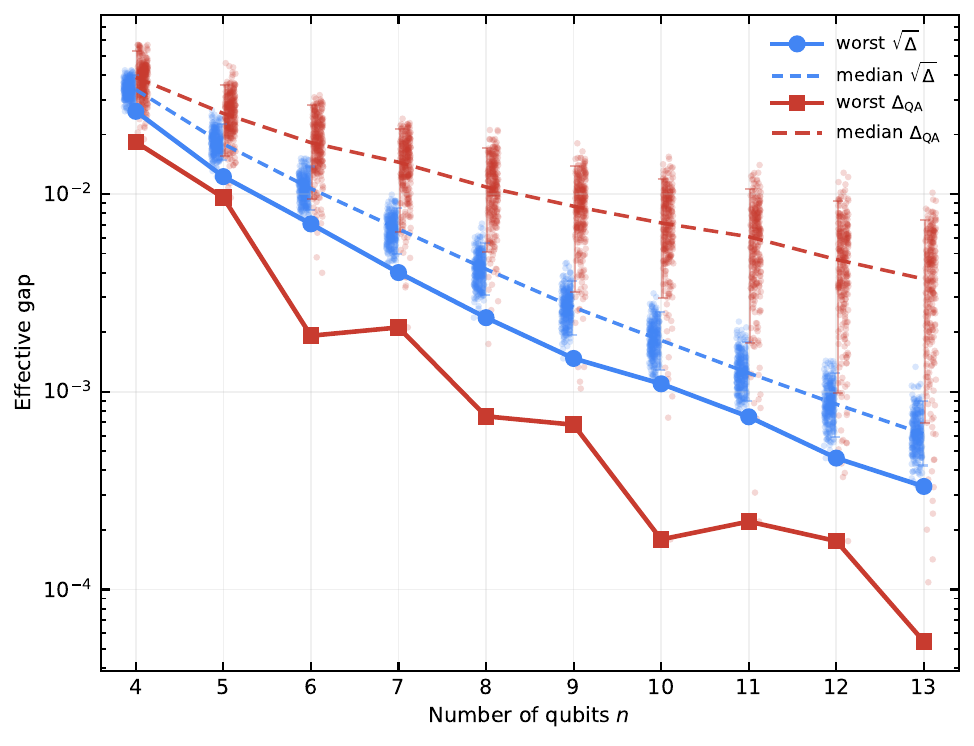}
        \caption{Minimal effective gap scaling of accelerated QZD and transverse-field QA paths on random 3-SAT instances with a unique satisfying assignment. The small low intensity points show effective gaps $\sqrt{\Delta}$ (blue) and $\Delta_{\mathrm{QA}}$ (red), corresponding to the normalized Hamiltonian paths $\widehat H(\theta)$ and $\widehat H_{\mathrm{QA}}(\theta)$, for each of the 300 random instances. The normalization fixes the total interaction strength, with $\widehat H(\theta)=H(\theta)/\bar{j}$ and $\widehat H_{\mathrm{QA}}(\theta)=H_{\mathrm{QA}}(\theta)/[(1-\theta)n+\theta \bar{j}]$. Solid curves with large dots (blue) and squares (red) show the minimal values over the sampled instances at each $n$. Dashed curves show the median values at each $n$. Smaller minimum effective gaps imply worse runtimes according to the inverse-gap dependence in Table~\ref{tab:gap-scaling}.} 
    \label{fig:ff_qa_gaps}
\end{figure}

As a benchmark problem, we consider a 3-SAT Hamiltonian with a single solution, $H=\sum_{j=1}^{m}\Pi_j$, where each $\Pi_j$ projects onto the assignment violating the corresponding clause on 3 bits and acts as the identity on the remaining qubits, as described in Sec.~\ref{ssec:classicalH}. For each $n=4,\ldots,13$, we consider 300 random 3-SAT instances with $m=\operatorname{round}(\alpha n)$ and $\alpha=4.267$, chosen near the classical asymptotic satisfiability threshold \cite{Mertens2006}. The clauses are formed by choosing three distinct variables uniformly at random and negating each independently with probability $1/2$. We retain only instances with a unique satisfying assignment. 
Note that this draws at least one instance from the hardest $1\%$ of the sampling distribution with probability $1-0.99^{300}\simeq95\%$. 
We compare the minimal gap $\Delta_{\rm QA}$ of $H_{\rm QA}(\theta)$ with the minimal square root gap $\sqrt{\Delta}$ of $H(\theta)$ on the same instances, calling them the effective gap. The results are summarized in Figure \ref{fig:ff_qa_gaps}; the instance with the smallest minimal effective gap indicates the relevant worst-case performance. To identify the value $\theta$ giving the minimal value of the gap $\Delta_{\rm QA}$, we perform a grid-based global search followed by local minimization. For the frustration-free path, we set $\underline{\theta}(n)$ such that the initial state $\ket{\psi_0}=\ket{++...+}$ has a fidelity $0.7$ with the kernel of $H(\underline{\theta})$, and we check that $\Delta(\theta)$ is monotonically increasing with $\theta$.

Figure~\ref{fig:ff_qa_gaps} shows that the empirical minimum of $\sqrt{\Delta}$ (blue symbols) lies systematically above that of $\Delta_{\mathrm{QA}}$ (red symbol), thus promising a better scaling by gap-amplification of the QZD Hamiltonian. The QA gap does show a larger median value throughout the simulated range, but its distributions exhibit broader lower tails and less regular sample minima. It is worth investigating this tail behavior to better characterize the actual advantage of $\sqrt{\Delta}$ over $\Delta_{\rm QA}$.

We note that the slope of the empirical minima of $\log_2\sqrt{\Delta}$ with $n$ appears to become slightly less negative as $n$ increases, suggesting that $\Delta$ might scale like the exponential of a sublinear function of $n$. This remains of course highly hypothetical, given the polynomial prefactors, the small values of $n$ and the relatively small set of instances that are numerically explored here. A least squares fit to the minimal gap that is of the form $2^{-cn^p}$ gives $p\simeq0.64$ and $c\simeq2.28$. Over the finite-size window $n\in[9,13]$, the consecutive slopes of $\log_2\sqrt{\Delta}$ range from $-0.69$ to $-0.43$. These values are close to the slope $-\tfrac{1}{2}$ associated with Grover's search algorithm \cite{Grover1996}, whose runtime scales as $\mathcal{O}(2^{n/2})$, corresponding to an inverse-runtime scaling of $2^{-n/2}$. We note that a recent work reports a classical subexponential runtime of $\mathcal{O}(2^{n/\sqrt{\ln n}})$ for sparse $k$-SAT \cite{OpenAI2026ETH}, while our finite-size results suggest the possibility of a more favorable asymptotic scaling.\\

This encourages the further investigation of accelerated QZD-based algorithms, not only for computational problems but also for finding the ground state of general frustration-free Hamiltonians.


\section{Conclusion and outlook}

\noindent\textit{Summary.} This work has focused on accelerating quantum protocols for preparing unknown ground states of frustration-free Hamiltonians by making use of ancilla-assisted amplification of the minimal gap during either a quantum Zeno dragging protocol or a quantum annealing protocol. 
While this was motivated here by the QZD paradigm of quantum computing, with a Hamiltonian defined by the instantaneous measurement projectors, we further showed that such a QZD Hamiltonian also offers a frustration-free parent Hamiltonian for quantum annealing. Quantum annealing under that parent Hamiltonian can then also be accelerated by this ancilla-assisted amplification of the minimal gap, improving on known enhancements of quantum annealing due to phase randomization~\cite{BoixoKnillSomma2009}. The dragging path parameter $\theta$ varies the Hamiltonian by progressively opening the angle between vectors of a non-orthonormal basis for each subsystem. These vectors are used to define the projectors that constitute the terms of the Hamiltonian 
and are varied throughout the path while maintaining the frustration-free nature of the Hamiltonian. The Hamiltonian gap can become very small and becomes the runtime bottleneck when the projectors are almost parallel.

Our ancilla-assisted minimal gap amplification is derived by making a Stinespring dilation of the problem Hamiltonian that is constructed as a sum of local projectors. We showed here that the Stinespring dilation provides a square root magnification of the original Hamiltonian spectral gap, leading to a
$\widetilde{\mathcal{O}}(1/\sqrt{\Delta})$ runtime upper bound for frustration-free ground state preparation, instead of the $1/\Delta$ upper bound derived from canonical QZD \cite{zhang2026optimal}, where $\Delta$ is the minimum gap. Overall, this constitutes a square root speedup in time-to-solution for a QZD-based ground state preparation protocol. We further showed that this minimal gap amplification and consequent square root speedup in time-to-solution is applicable to any quantum computation protocol that can be formulated in terms of local frustration-free Hamiltonians. Specifically, it applies directly to quantum annealing protocols.

We then extended the accelerated QZD protocol from commuting to non-commuting Hamiltonian terms by using a randomized approach to the construction of the frustration-free path from the initial state to the target solution state. 
This accelerated QZD for non-commuting Hamiltonians also applies to systems for which the final projectors are not diagonal in the computational basis, allowing targeting of entangled states, and also to systems of qudits in addition to qubits. 
The extension to non-commuting Hamiltonians offers significant potential for more challenging quantum computations and also introduces open questions regarding optimization of the scaling of the minimal gap with the number of qubits (qudits) in this setting. Indeed, in the generalized frustration-free Hamiltonian setting the gap does not necessarily change monotonically during the computation, and depends on the choices made by the randomized construction.\\

\noindent\textit{Two complementary perspectives of this work.} The results in this paper can be viewed from two complementary perspectives. 
The first is the identification of a new dissipative mechanism that is built on gap amplification via introduction of a Stinespring-dilated Hamiltonian and that leads to a $\widetilde{\mathcal{O}}(1/\sqrt{\Delta})$ runtime upper bound for measurement-driven ground-state preparation, showing a square root speedup in time-to-solution relative to  a non-accelerated QZD algorithm.
The second, complementary perspective is that the QZD Hamiltonian provides a novel interpolating parent Hamiltonian that is frustration-free over the entire path from initial to solution state. This is in contradistinction to the situation in quantum annealing, where the interpolating Hamiltonian is in general only frustration-free at very particular values of the interpolating parameter. The corresponding frustration-free interpolating Hamiltonian offers the possibility to quadratically improve the scaling of both standard quantum annealing and its phase-randomized enhanced variant (Table~\ref{tab:gap-scaling}).\\

\noindent \textit{Numerical results.}
Numerical tests on the benchmark $k$-SAT problem with $k=3$ and a single solution, running over 300 random instances near the classical asymptotic satisfiability threshold, showed that the accelerated QZD  procedure performs better than the standard quantum annealing Hamiltonian path, with the minimal effective gap $\sqrt{\Delta}$ of the parent Hamiltonian being significantly larger than the corresponding minimal effective gap $\Delta_{\text{QA}}$ for standard quantum annealing. Furthermore, the gap of our protocol seems to monotonically increase with $\theta$. This opens the door for a multi-order perturbation analysis near $\theta=0$ to seek a fully analytic convergence bound in future work, and to compare it to the scaling of digital algorithms like Grover or Schoening. In terms of runtime, our numerical investigation on 3-SAT with relatively small $n$ values shows the minimal effective gap scaling comparable to a Grover unstructured search. We note that this is worse than the scaling obtained by making amplitude amplification on Schoening's classical algorithm. However, the numerical results also indicate some change in the slope of $\log_2\sqrt{\Delta}$ as $n$ increases, thus not excluding that a better scaling may emerge at large $n$.\\

\noindent\textit{Applications.}
While the numerical example in Section~\ref{sec:3} focused on Boolean constraint satisfaction problems, our accelerated QZD approach is immediately applicable to the solution of ground states for frustration-free Hamiltonians of many-body and condensed matter physics.  A particularly useful target application here is the use of accelerated QZD for ground-state preparation of noncommuting Hamiltonians, such as the AKLT and Majumdar--Ghosh models \cite{Affleck1987,MajumdarGhosh1969}, MPS and PEPS parent Hamiltonians \cite{perez2007matrix,Schuch2010}, as well as Levin--Wen string-net and suitable quantum dimer models \cite{LevinWen2005,RokhsarKivelson1988}. Beyond preparing states with known structure, the method could provide access to ground states of less well-understood systems, allowing repeated preparations and measurements of correlations and entanglement-related properties that may help characterize their quantum phases. For example, quantum dimer models illustrate how relatively simple local Hamiltonians can give rise to ground-state phases and transitions that are challenging to characterize \cite{MoessnerSondhi2001}.

In addition, beyond these applications in physics, many other classes of computational problems can be mapped to frustration-free Hamiltonians. These include finding the logical code space of quantum stabilizer and subsystem error correcting codes \cite{kitaev2003fault}, solving for generators of stochastic dynamics and bounding mixing times of Markov Monte Carlo sampling algorithms \cite{aharonov2003adiabatic, bravyi2010complexity}, solution of graph coloring and tiling problems \cite{berger1966undecidability, gottesman2009quantum}, and solution of the subspace intersection problem, also known as k-QSAT \cite{bravyi2006efficient, gosset2016quantum, ambainis2012quantum, kitaev2002classical}.\\

\noindent\textit{Comparison with unitary gate based computations.} While our focus in this work has been on approaches that may have a direct physical implementation, like QZD and quantum annealing, in the long term a universal quantum computer employing digital algorithms based on unitary gates might be able not only to simulate any such evolution with constant overhead, but also to solve the frustration-free problems discussed here even more efficiently. We note that there exist unitary analogs of the square root acceleration found here for the dissipative QZD algorithm. In particular,~\cite{Fang2026QSVT} used the quantum singular value transformation (QSVT) together with the detectability lemma to derive a square root speedup in the spectral gap dependence for Gibbs state preparation of locally commuting Hamiltonians, and  ~\cite{keen2021quantum} noted that amplitude amplification could be added to ground-state preparation using linear combination of unitaries (LCU) and the Hubbard-Stratonovich transformation of a ground state projection operator, to similarly achieve a square root speedup for frustration-free Hamiltonians. Our results can thus also be viewed as a more hardware-friendly and near-term shortcut to implementing such gate-based quantum algorithms.

Another significant advantage over standard gate-based algorithms like Grover search or amplitude amplification on Schoening's algorithm is that our protocol is not restricted to computational basis problems and also applies to the more challenging ground state preparation of entangled ground states of non-commuting frustration-free Hamiltonians.\\

\noindent\textit{Outlook for improvements/future work.} There remains substantial room for further improvements of the accelerated QZD algorithm. These include better choices of the interpolating Hamiltonian $H(\theta)$ that preserve frustration-freeness, in particular implementing schedules with subsystem-dependent $\theta_j$ values. This is particularly relevant for the study of non-commuting frustration-free settings, where we have shown that a randomized construction works without any optimization, so optimization of the schedule is a natural next step. More specifically, the choice of the states $\ket{\eta_\ell}$ may have a significant impact on the gap $\Delta(\theta)$, e.g.~enabling notable shortcuts for problems where we have some prior information or insight about the solution.

The convergence analysis in this work is also not completely closed. A more detailed analytical and numerical characterization of the spectral gap of $H(\theta)$ along the path --- in particular, (dis)proving that it monotonically increases with $\theta$ for classical computational problems --- is still open, but seems more accessible than in quantum annealing.\\

\bibliographystyle{quantum}
\bibliography{main.bib}

\begin{thebibliography}{10}

\bibitem{Burgarth2020quantumzenodynamics}
Daniel Burgarth, Paolo Facchi, Hiromichi Nakazato, Saverio Pascazio, and Kazuya Yuasa.
\newblock ``Quantum {Z}eno {D}ynamics from {G}eneral {Q}uantum {O}perations''.
\newblock \href{https://dx.doi.org/10.22331/q-2020-07-06-289}{{Quantum} {\bf 4}, 289}~(2020).

\bibitem{benjamin2017measurement}
Simon~C Benjamin, Liming Zhao, and Joseph~F Fitzsimons.
\newblock ``Measurement-driven quantum computing: Performance of a 3-{SAT} solver''~(2017).
\newblock  \href{http://arxiv.org/abs/1711.02687}{arXiv:1711.02687}.

\bibitem{PhysRevLett.120.020505}
S.~Hacohen-Gourgy, L.~P. Garc{\'{\i}}a-Pintos, L.~S. Martin, J.~Dressel, and I.~Siddiqi.
\newblock ``Incoherent qubit control using the quantum {Z}eno effect''.
\newblock \href{https://dx.doi.org/10.1103/PhysRevLett.120.020505}{Phys. Rev. Lett. {\bf 120}, 020505}~(2018).

\bibitem{lewalle2024prxq}
Philippe Lewalle, Yipei Zhang, and K.~Birgitta Whaley.
\newblock ``Optimal {Z}eno dragging for quantum control: A shortcut to {Z}eno with action-based scheduling optimization''.
\newblock \href{https://dx.doi.org/10.1103/PRXQuantum.5.020366}{PRX Quantum {\bf 5}, 020366}~(2024).

\bibitem{zhang2024_ksat}
Yipei Zhang, Philippe Lewalle, and K~Birgitta Whaley.
\newblock ``Solving k--{SAT} problems with generalized quantum measurement''.
\newblock \href{https://dx.doi.org/https://doi.org/10.1038/s41534-025-01069-y}{npj Quantum Information {\bf 11}, 170}~(2025).

\bibitem{zhang2026optimal}
Yipei Zhang, Alain Sarlette, Philippe Lewalle, Tathagata Karmakar, Thilo Scharnhorst, and K.~Birgitta Whaley.
\newblock ``Optimal schedule of multi-channel quantum {Z}eno dragging with application to solving the k-{SAT} problem''.
\newblock \href{https://dx.doi.org/10.22331/q-2026-07-20-2167}{Quantum {\bf 10}, 2167}~(2026).

\bibitem{BoixoKnillSomma2009}
Sergio Boixo, Emanuel Knill, and Rolando~D. Somma.
\newblock ``Eigenpath traversal by phase randomization''.
\newblock \href{https://dx.doi.org/10.26421/QIC9.9-10-7}{Quantum Information and Computation {\bf 9}, 833--855}~(2009).

\bibitem{subacsi2019quantum}
Yi{\u{g}}it Suba{\c{s}}{\i}, Rolando~D. Somma, and Davide Orsucci.
\newblock ``Quantum algorithms for systems of linear equations inspired by adiabatic quantum computing''.
\newblock \href{https://dx.doi.org/10.1103/PhysRevLett.122.060504}{Physical Review Letters {\bf 122}, 060504}~(2019).
\newblock  \href{http://arxiv.org/abs/1805.10549}{arXiv:1805.10549}.

\bibitem{mcardle2020quantum}
Sam McArdle, Suguru Endo, Al{\'a}n Aspuru-Guzik, Simon~C Benjamin, and Xiao Yuan.
\newblock ``Quantum chemistry in the age of quantum computing''.
\newblock \href{https://dx.doi.org/10.1103/RevModPhys.92.015003}{Reviews of Modern Physics {\bf 92}, 015003}~(2020).

\bibitem{abbas_challenges_2024}
Amira Abbas, Andris Ambainis, Brandon Augustino, Andreas Bärtschi, Harry Buhrman, Carleton Coffrin, Giorgio Cortiana, Vedran Dunjko, Daniel~J. Egger, Bruce~G. Elmegreen, Nicola Franco, Filippo Fratini, Bryce Fuller, Julien Gacon, Constantin Gonciulea, Sander Gribling, Swati Gupta, Stuart Hadfield, Raoul Heese, Gerhard Kircher, Thomas Kleinert, Thorsten Koch, Georgios Korpas, Steve Lenk, Jakub Marecek, Vanio Markov, Guglielmo Mazzola, Stefano Mensa, Naeimeh Mohseni, Giacomo Nannicini, Corey O'Meara, Elena~Peña Tapia, Sebastian Pokutta, Manuel Proissl, Patrick Rebentrost, Emre Sahin, Benjamin C.~B. Symons, Sabine Tornow, Victor Valls, Stefan Woerner, Mira~L. Wolf-Bauwens, Jon Yard, Sheir Yarkoni, Dirk Zechiel, Sergiy Zhuk, and Christa Zoufal.
\newblock ``Challenges and {Opportunities} in {Quantum} {Optimization}''.
\newblock \href{https://dx.doi.org/10.1038/s42254-024-00770-9}{Nature Reviews Physics {\bf 6}, 718--735}~(2024).

\bibitem{kitaev2002classical}
A.~Yu. Kitaev, A.~H. Shen, and M.~N. Vyalyi.
\newblock ``Classical and quantum computation''.
\newblock Volume~47 of Graduate Studies in Mathematics.
\newblock American Mathematical Society. Providence, Rhode Island~(2002).

\bibitem{6686212}
David Gosset and Daniel Nagaj.
\newblock ``Quantum 3-{SAT} {I}s {QMA}1-{C}omplete''.
\newblock In 2013 IEEE 54th Annual Symposium on Foundations of Computer Science.
\newblock \href{https://dx.doi.org/10.1109/FOCS.2013.86}{Pages 756--765}.
\newblock ~(2013).

\bibitem{koch_quantum_2026}
Thorsten Koch, David~E. Bernal~Neira, Ying Chen, Giorgio Cortiana, Daniel~J. Egger, Raoul Heese, Narendra~N. Hegade, Alejandro Gomez~Cadavid, Rhea Huang, Toshinari Itoko, Thomas Kleinert, Pedro Maciel~Xavier, Naeimeh Mohseni, Jhon~A. Montanez-Barrera, Koji Nakano, Giacomo Nannicini, Corey O’Meara, Justin Pauckert, Manuel Proissl, Anurag Ramesh, Maximilian Schicker, Noriaki Shimada, Mitsuharu Takeori, Víctor Valls, David Van~Bulck, Stefan Woerner, and Christa Zoufal.
\newblock ``The {Quantum} {Optimization} {Benchmarking} {Library}''.
\newblock \href{https://dx.doi.org/10.1038/s43588-026-00991-1}{Nature Computational Science {\bf 6}, 653--671}~(2026).

\bibitem{Affleck1987}
Ian Affleck, Tom Kennedy, Elliott~H. Lieb, and Hal Tasaki.
\newblock ``Rigorous results on valence-bond ground states in antiferromagnets''.
\newblock \href{https://dx.doi.org/10.1103/PhysRevLett.59.799}{Physical Review Letters {\bf 59}, 799--802}~(1987).

\bibitem{Fannes1992}
M.~Fannes, B.~Nachtergaele, and R.~F. Werner.
\newblock ``Finitely correlated states on quantum spin chains''.
\newblock \href{https://dx.doi.org/10.1007/BF02099178}{Communications in Mathematical Physics {\bf 144}, 443--490}~(1992).

\bibitem{PerezGarcia2008}
D.~P{\'e}rez-Garc{\'i}a, F.~Verstraete, M.~M. Wolf, and J.~I. Cirac.
\newblock ``{PEPS} as unique ground states of local hamiltonians''.
\newblock \href{https://dx.doi.org/10.26421/qic8.6-7-6}{Quantum Information and Computation {\bf 8}, 650--663}~(2008).

\bibitem{Schuch2010}
Norbert Schuch, Ignacio Cirac, and David P{\'e}rez-Garc{\'i}a.
\newblock ``{PEPS} as ground states: Degeneracy and topology''.
\newblock \href{https://dx.doi.org/10.1016/j.aop.2010.05.008}{Annals of Physics {\bf 325}, 2153--2192}~(2010).

\bibitem{LevinWen2005}
Michael~A. Levin and Xiao-Gang Wen.
\newblock ``String-net condensation: A physical mechanism for topological phases''.
\newblock \href{https://dx.doi.org/10.1103/PhysRevB.71.045110}{Physical Review B {\bf 71}, 045110}~(2005).

\bibitem{RokhsarKivelson1988}
Daniel~S. Rokhsar and Steven~A. Kivelson.
\newblock ``Superconductivity and the quantum hard-core dimer gas''.
\newblock \href{https://dx.doi.org/10.1103/PhysRevLett.61.2376}{Physical Review Letters {\bf 61}, 2376--2379}~(1988).

\bibitem{nielsen2000quantum}
Michael~A. Nielsen and Isaac~L. Chuang.
\newblock ``Quantum computation and quantum information: 10th anniversary edition''.
\newblock \href{https://dx.doi.org/10.1017/CBO9780511976667}{Cambridge University Press}. Cambridge, UK~(2010).

\bibitem{kitaev2003fault}
A.Yu. Kitaev.
\newblock ``Fault-tolerant quantum computation by anyons''.
\newblock \href{https://dx.doi.org/https://doi.org/10.1016/S0003-4916(02)00018-0}{Annals of Physics {\bf 303}, 2--30}~(2003).

\bibitem{somma2013spectral}
R.~D. Somma and S.~Boixo.
\newblock ``Spectral gap amplification''.
\newblock \href{https://dx.doi.org/10.1137/120871997}{SIAM Journal on Computing {\bf 42}, 593--610}~(2013).

\bibitem{SmithLeung2006}
Graeme Smith and Debbie Leung.
\newblock ``Typical entanglement of stabilizer states''.
\newblock \href{https://dx.doi.org/10.1103/PhysRevA.74.062314}{Phys. Rev. A {\bf 74}, 062314}~(2006).

\bibitem{PhysRevA.100.032331}
Liming Zhao, Carlos~A. P{\'e}rez-Delgado, Simon~C. Benjamin, and Joseph~F. Fitzsimons.
\newblock ``Measurement-driven analog of adiabatic quantum computation for frustration-free hamiltonians''.
\newblock \href{https://dx.doi.org/10.1103/PhysRevA.100.032331}{Phys. Rev. A {\bf 100}, 032331}~(2019).

\bibitem{keen2021quantum}
Trevor Keen, Eugene Dumitrescu, and Yan Wang.
\newblock ``Quantum algorithms for ground-state preparation and green's function calculation''~(2021).
\newblock  \href{http://arxiv.org/abs/2112.05731}{arXiv:2112.05731}.

\bibitem{Fang2026QSVT}
Di~Fang, Jianfeng Lu, Yu~Tong, and Chu Zhao.
\newblock ``Quantum gibbs sampling through the detectability lemma''~(2026).
\newblock  \href{http://arxiv.org/abs/2604.07214}{arXiv:2604.07214}.

\bibitem{Temme2011}
K.~Temme, T.~J. Osborne, K.~G. Vollbrecht, D.~Poulin, and F.~Verstraete.
\newblock ``Quantum metropolis sampling''.
\newblock \href{https://dx.doi.org/10.1038/nature09770}{Nature {\bf 471}, 87--90}~(2011).

\bibitem{Chen2023Gibbs}
Chi-Fang Chen, Michael~J. Kastoryano, and Andr{\'a}s Gily{\'e}n.
\newblock ``An efficient and exact noncommutative quantum {Gibbs} sampler''~(2023).
\newblock  \href{http://arxiv.org/abs/2311.09207}{arXiv:2311.09207}.

\bibitem{Dur2005}
W.~D{\"u}r, M.~Hein, J.~I. Cirac, and H.-J. Briegel.
\newblock ``Standard forms of noisy quantum operations via depolarization''.
\newblock \href{https://dx.doi.org/10.1103/PhysRevA.72.052326}{Physical Review A {\bf 72}, 052326}~(2005).

\bibitem{sattath2016local}
Or~Sattath, Siddhardh~C. Morampudi, Chris~R. Laumann, and Roderich Moessner.
\newblock ``When a local hamiltonian must be frustration-free''.
\newblock \href{https://dx.doi.org/10.1073/pnas.1519833113}{Proceedings of the National Academy of Sciences {\bf 113}, 6433--6437}~(2016).

\bibitem{poyatos1996quantum}
J.~F. Poyatos, J.~I. Cirac, and P.~Zoller.
\newblock ``Quantum reservoir engineering with laser cooled trapped ions''.
\newblock \href{https://dx.doi.org/10.1103/PhysRevLett.77.4728}{Phys. Rev. Lett. {\bf 77}, 4728--4731}~(1996).

\bibitem{lloyd2001engineering}
Seth Lloyd and Lorenza Viola.
\newblock ``Engineering quantum dynamics''.
\newblock \href{https://dx.doi.org/10.1103/PhysRevA.65.010101}{Phys. Rev. A {\bf 65}, 010101(R)}~(2001).

\bibitem{verstraete2009quantum}
Frank Verstraete, Michael~M. Wolf, and J.~Ignacio~Cirac.
\newblock ``Quantum computation and quantum-state engineering driven by dissipation''.
\newblock \href{https://dx.doi.org/10.1038/nphys1342}{Nature Physics {\bf 5}, 633--636}~(2009).

\bibitem{sarlette2011stabilization}
A.~Sarlette, J.~M. Raimond, M.~Brune, and P.~Rouchon.
\newblock ``Stabilization of nonclassical states of the radiation field in a cavity by reservoir engineering''.
\newblock \href{https://dx.doi.org/10.1103/PhysRevLett.107.010402}{Phys. Rev. Lett. {\bf 107}, 010402}~(2011).

\bibitem{johnson2017exact}
Peter~D. Johnson, Francesco Ticozzi, and Lorenza Viola.
\newblock ``Exact stabilization of entangled states in finite time by dissipative quantum circuits''.
\newblock \href{https://dx.doi.org/10.1103/PhysRevA.96.012308}{Phys. Rev. A {\bf 96}, 012308}~(2017).

\bibitem{roy2020measurement}
Sthitadhi Roy, J.~T. Chalker, I.~V. Gornyi, and Yuval Gefen.
\newblock ``Measurement-induced steering of quantum systems''.
\newblock \href{https://dx.doi.org/10.1103/PhysRevResearch.2.033347}{Phys. Rev. Res. {\bf 2}, 033347}~(2020).

\bibitem{campagne2020quantum}
P.~Campagne-Ibarcq, A.~Eickbusch, S.~Touzard, E.~Zalys-Geller, N.~E. Frattini, V.~V. Sivak, P.~Reinhold, S.~Puri, S.~Shankar, R.~J. Schoelkopf, L.~Frunzio, M.~Mirrahimi, and M.~H. Devoret.
\newblock ``Quantum error correction of a qubit encoded in grid states of an oscillator''.
\newblock \href{https://dx.doi.org/10.1038/s41586-020-2603-3}{Nature {\bf 584}, 368--372}~(2020).

\bibitem{Childs2021Trotter}
Andrew~M. Childs, Yuan Su, Minh~C. Tran, Nathan Wiebe, and Shuchen Zhu.
\newblock ``Theory of trotter error with commutator scaling''.
\newblock \href{https://dx.doi.org/10.1103/PhysRevX.11.011020}{Physical Review X {\bf 11}, 011020}~(2021).

\bibitem{bollinger1996optimal}
J.~J~. Bollinger, Wayne~M. Itano, D.~J. Wineland, and D.~J. Heinzen.
\newblock ``Optimal frequency measurements with maximally correlated states''.
\newblock \href{https://dx.doi.org/10.1103/PhysRevA.54.R4649}{Phys. Rev. A {\bf 54}, R4649(R)--R4652(R)}~(1996).

\bibitem{degen2017quantum}
C.~L. Degen, F.~Reinhard, and P.~Cappellaro.
\newblock ``Quantum sensing''.
\newblock \href{https://dx.doi.org/10.1103/RevModPhys.89.035002}{Rev. Mod. Phys. {\bf 89}, 035002}~(2017).

\bibitem{boixo2010fast}
S.~Boixo, E.~Knill, and R.~D. Somma.
\newblock ``Fast quantum algorithms for traversing paths of eigenstates''~(2010).
\newblock  \href{http://arxiv.org/abs/1005.3034}{arXiv:1005.3034}.

\bibitem{Chiang2014Eigenpath}
Hao-Tien Chiang, Guanglei Xu, and Rolando~D. Somma.
\newblock ``Improved bounds for eigenpath traversal''.
\newblock \href{https://dx.doi.org/10.1103/PhysRevA.89.012314}{Phys. Rev. A {\bf 89}, 012314}~(2014).

\bibitem{AlbashLidar2018}
Tameem Albash and Daniel~A. Lidar.
\newblock ``Adiabatic quantum computation''.
\newblock \href{https://dx.doi.org/10.1103/RevModPhys.90.015002}{Reviews of Modern Physics {\bf 90}, 015002}~(2018).

\bibitem{cunningham2024eigenpath}
Joseph Cunningham and J\'{e}r\'{e}mie Roland.
\newblock ``{Eigenpath Traversal by Poisson-Distributed Phase Randomisation}''.
\newblock In Fr\'{e}d\'{e}ric Magniez and Alex~Bredariol Grilo, editors, 19th Conference on the Theory of Quantum Computation, Communication and Cryptography (TQC 2024).
\newblock \href{https://dx.doi.org/10.4230/LIPIcs.TQC.2024.7}{Volume 310 of Leibniz International Proceedings in Informatics (LIPIcs), pages 7:1--7:20}.
\newblock Dagstuhl, Germany~(2024). Schloss Dagstuhl -- Leibniz-Zentrum f{\"u}r Informatik.

\bibitem{Farhi2001}
Edward Farhi, Jeffrey Goldstone, Sam Gutmann, Joshua Lapan, Andrew Lundgren, and Daniel Preda.
\newblock ``A quantum adiabatic evolution algorithm applied to random instances of an np-complete problem''.
\newblock \href{https://dx.doi.org/10.1126/science.1057726}{Science {\bf 292}, 472--475}~(2001).

\bibitem{ElgartHagedorn2012}
Alexander Elgart and George~A. Hagedorn.
\newblock ``A note on the switching adiabatic theorem''.
\newblock \href{https://dx.doi.org/10.1063/1.4748968}{Journal of Mathematical Physics {\bf 53}, 102202}~(2012).

\bibitem{Mertens2006}
Stephan Mertens, Marc M{\'e}zard, and Riccardo Zecchina.
\newblock ``Threshold values of random k-{SAT} from the cavity method''.
\newblock \href{https://dx.doi.org/10.1002/rsa.20090}{Random Structures \& Algorithms {\bf 28}, 340--373}~(2006).

\bibitem{Grover1996}
Lov~K. Grover.
\newblock ``A fast quantum mechanical algorithm for database search''.
\newblock In Proceedings of the 28th Annual ACM Symposium on Theory of Computing.
\newblock \href{https://dx.doi.org/10.1145/237814.237866}{Pages 212--219}.
\newblock ACM~(1996).

\bibitem{OpenAI2026ETH}
{OpenAI}.
\newblock ``{The Exponential Time Hypothesis is False}''.
\newblock OpenAI Math Release preprint \href{https://github.com/openai/math/blob/main/preprints/The-Exponential-Time-Hypothesis-is-False-October-25-2026/paper.pdf}{OAI:The-Exponential-Time-Hypothesis-is-False-October-25-2026}~(2026).

\bibitem{MajumdarGhosh1969}
Chanchal~K. Majumdar and Dipan~K. Ghosh.
\newblock ``On next-nearest-neighbor interaction in linear chain. {I}''.
\newblock \href{https://dx.doi.org/10.1063/1.1664978}{Journal of Mathematical Physics {\bf 10}, 1388--1398}~(1969).

\bibitem{perez2007matrix}
D.~Perez-Garcia, F.~Verstraete, M.~M. Wolf, and J.~I. Cirac.
\newblock ``Matrix product state representations''~(2007).
\newblock  \href{http://arxiv.org/abs/quant-ph/0608197}{arXiv:quant-ph/0608197}.

\bibitem{MoessnerSondhi2001}
R.~Moessner and S.~L. Sondhi.
\newblock ``Resonating valence bond phase in the triangular lattice quantum dimer model''.
\newblock \href{https://dx.doi.org/10.1103/PhysRevLett.86.1881}{Physical Review Letters {\bf 86}, 1881--1884}~(2001).

\bibitem{aharonov2003adiabatic}
Dorit Aharonov and Amnon Ta-Shma.
\newblock ``Adiabatic quantum state generation and statistical zero knowledge''.
\newblock \href{https://dx.doi.org/10.1145/780542.780546}{Proceedings of the Thirty-Fifth Annual ACM Symposium on Theory of Computing (STOC)Pages 20--29}~(2003).

\bibitem{bravyi2010complexity}
Sergey Bravyi and Barbara~M. Terhal.
\newblock ``Complexity of stoquastic frustration-free {H}amiltonians''.
\newblock \href{https://dx.doi.org/10.1137/08072689X}{SIAM Journal on Computing {\bf 39}, 1462--1485}~(2010).

\bibitem{berger1966undecidability}
Robert Berger.
\newblock ``The undecidability of the domino problem''.
\newblock Number~66 in Memoirs of the American Mathematical Society. American Mathematical Society. Providence, RI~(1966).

\bibitem{gottesman2009quantum}
Daniel Gottesman and Sandy Irani.
\newblock ``The quantum and classical complexity of translationally invariant tiling and {H}amiltonian problems''.
\newblock \href{https://dx.doi.org/10.1109/FOCS.2009.22}{Proceedings of the 50th Annual IEEE Symposium on Foundations of Computer Science (FOCS)Pages 95--104}~(2009).

\bibitem{bravyi2006efficient}
Sergey Bravyi.
\newblock ``Efficient algorithm for a quantum analogue of 2-{SAT}''~(2006).
\newblock  \href{http://arxiv.org/abs/quant-ph/0602108}{arXiv:quant-ph/0602108}.

\bibitem{gosset2016quantum}
David Gosset and Daniel Nagaj.
\newblock ``Quantum 3-{SAT} is {QMA}$_1$-complete''.
\newblock \href{https://dx.doi.org/10.1137/140955706}{SIAM Journal on Computing {\bf 45}, 1080--1128}~(2016).

\bibitem{ambainis2012quantum}
Andris Ambainis, Julia Kempe, and Or~Sattath.
\newblock ``A quantum {L}ov{'a}sz local lemma''.
\newblock \href{https://dx.doi.org/10.1145/2371656.2371659}{Journal of the ACM {\bf 59}, 1--24}~(2012).

\end{thebibliography}
\appendix
\section{Derivations and Intermediate results}\label{sec:appA}

Here we first summarize how to compute the unitary in \eqref{eq:expiW} and the corresponding time evolution of the density matrix \eqref{eq:StinespringFiniteTime}, with the dilated Hamiltonian $W$ that appears in Theorem \ref{prop:1}. We then prove Theorem \ref{prop:6}, which generalizes the QZD-based ground state preparation presented in Section~\ref{sec:2.1} beyond the computational basis and beyond separable solutions, to arrive at the generalized state preparation protocol presented in Section~\ref{sec:2.2}.

\subsection{Evolution under gap-amplified Hamiltonian $W$}

Define $W$ as in \eqref{eq:LiftedW}. Making a Taylor expansion of $e^{-i t W}$ and using the orthogonality of the ancilla states $\ket{0},\ket{j_1},\ket{j_2}$ we have:
\begin{eqnarray*}
    W^2 &=& \sum_{j_1,j_2 = 1}^{\bar{j}} \Big( \Pi_{j_1} \otimes \left(|0\rangle\langle {j_1}| + |{j_1}\rangle\langle 0| \right) \Big)  \Big( \Pi_{j_2} \otimes \left(|0\rangle\langle {j_2}| + |{j_2}\rangle\langle 0| \right) \Big) \\
&=& \sum_{j_1=1}^{\bar{j}} \Pi_{j_1} \otimes \ket{0}\bra{0} + \sum_{j_1,j_2 = 1}^{\bar{j}} (\Pi_{j_1}\Pi_{j_2}) \otimes \ket{j_1}\bra{j_2}  \; =  \;\tilde{H} \otimes \ket{0}\bra{0} + \sum_{j_1,j_2 = 1}^{\bar{j}} (\Pi_{j_1}\Pi_{j_2}) \otimes \ket{j_1}\bra{j_2} \; .
\end{eqnarray*}
Multiplying this expression by itself gives the even powers of $W$:
\begin{eqnarray*}
    W^{2k} &=& \tilde{H}^k \otimes \ket{0}\bra{0} +  \sum_{j_1,j_2 = 1}^{\bar{j}} (\Pi_{j_1} \tilde{H}^{k-1}\, \Pi_{j_2}) \otimes \ket{j_1}\bra{j_2} \; .
\end{eqnarray*}
One more pre-multiplication by $W$ gives the odd powers:
\begin{eqnarray*}
W^{2k+1} &=& \sum_{j=1}^{\bar{j}}(\Pi_j \tilde{H}^k) \otimes \ket{j}\bra{0}\; + \;  \sum_{j,j_2 = 1}^{\bar{j}} (\Pi_{j} \tilde{H}^{k-1}\, \Pi_{j_2}) \otimes \ket{0}\bra{j_2} \\
& = & \sum_{j=1}^{\bar{j}}(\Pi_j \tilde{H}^k) \otimes \ket{j}\bra{0}\; + \; (\tilde{H}^k \Pi_j) \otimes \ket{0}\bra{j}  \; . 
\end{eqnarray*}
Evaluating the coefficients of the Taylor expansion of the exponential and identifying the series that appear in each block $\ket{j_1}\bra{j_2}$, results in the evolution operator \eqref{eq:expiW}.
    
Applying this unitary evolution to the product state $\rho \otimes \ket{0}\bra{0}$ yields:
\begin{eqnarray*}
    e^{-i t W}\; (\rho \otimes \ket{0}\bra{0})\; e^{i t W} &=& \sum_{j_1,j_2=0}^{\bar{j}} \; \Big(\bra{j_1}e^{-i t W}\ket{0} \; \rho \; \bra{0}e^{itW}\ket{j_2} \Big)\otimes \ket{j_1}\bra{j_2}\; ,
\end{eqnarray*}
where the matrix elements $\bra{j_1}e^{-i t W}\ket{0}$ and $(\bra{j_2}e^{-i t W}\ket{0})^\dagger$ are identified as the corresponding components of the matrix in \eqref{eq:expiW}. 
Note that the ordering is such that $\ket{0}$ is located in the top row and $\ket{\overline{j}}$ in the bottom of the matrix. Taking the partial trace over the ancilla amounts to summing the diagonal elements $\big(\bra{j_1}e^{-i t W}\ket{0} \; \rho \; \bra{0}e^{itW}\ket{j_1} \big)$. It then follows directly that iteration $k$ updates the state on $\mathcal{H}_N$ according to \eqref{eq:StinespringFiniteTime}.\\

\subsection{Generalization beyond computational basis\label{app:generalize}}

We now give the detailed arguments and proofs for the construction in Section \ref{sec:2.2}, which generalizes the accelerated QZD for ground state preparation to target Hamiltonians which are frustration-free but whose terms $\Pi_j$ are not necessarily diagonal in the computational basis, nor in any common basis, and whose solution may be an entangled state.\\

First, we confirm that the proposed construction does indeed maintain the frustration-free character of $H(\theta,\eta)$ for all $\theta$.

\begin{proposition}\label{prop:3}
    With the projectors $\Pi_j(\theta,\eta)$ defined via the non-unitary operators $M_\ell(\theta)$ as in Section \ref{sec:2.2}, the Hamiltonian $H(\theta,\eta)=\sum_j \Pi_j(\theta,\eta)$ is frustration-free for all $\theta$ whenever $H=H(\pi/2)$ is frustration-free. Furthermore, for all $\theta>0$, the kernel of $H(\theta,\eta)$ has the same dimension as the kernel of $H$.
\end{proposition}
\begin{proof}
    Consider an arbitrary state $\ket{\psi_{\rm s}}$ in the kernel of $H$ and define $\ket{\psi_{\rm s}(\theta)} = M(\theta) \ket{\psi_{\rm s}}$, where $M(\theta)= \otimes_\ell M_\ell(\theta)$. Note that $\ket{\psi_{\rm s}(\theta)}$ does not necessarily have the same norm as $\ket{\psi_{\rm s}}$; this does not matter for the argument. Since $H$ is frustration-free, $\Pi_j \ket{\psi_{\rm s}}=0$ for every $j$. Writing a Schmidt decomposition 
    $$\ket{\psi_{\rm s}} = \sum_q \ket{\psi^{\rm s}_{j,q} } \otimes \ket{\psi^{\rm s}_{\setminus j, q}} $$
    with $\ket{\psi^{\rm s}_{j,q}}$ a state on the set of subsystems $S_j$, we necessarily have $\ket{\psi^{\rm s}_{j,q}} \in \mathfrak{K}_j$ for all $q$.
    The tensor product structure of $M(\theta)$ gives 
     $$\ket{\psi_{\rm s}(\theta)} = \sum_q \ket{\psi^{\rm s}_{j,q}(\theta)} \otimes \ket{\psi^{\rm s}_{\setminus j, q}(\theta)} \; ,  \quad \text{with $\ket{\psi^{\rm s}_{j,q}(\theta)} \in \mathfrak{K}_j(\theta)$ for all $q$}\; .$$
    Hence $\Pi_j(\theta,\eta) \ket{\psi_{\rm s}(\theta)} = 0$ for every $j$, implying that $H(\theta,\eta)\ket{\psi_{\rm s}(\theta)} = 0$ and $H(\theta,\eta)$ is frustration-free. 
    
    Every state in $\text{ker}\, H$ is thus mapped by $M(\theta)$ into $\text{ker}\, H(\theta,\eta)$, and since $M(\theta)$ is invertible, we have $\text{dim ker}\, H(\theta,\eta) \geq \text{dim ker}\, H$. The same argument can be applied in reverse to establish that $\text{ker}\, H(\theta,\eta)$ gets mapped by $M(\theta)^{-1}$ into $\text{ker}\, H$, implying that $\text{dim ker}\, H(\theta,\eta) = \text{dim ker}\, H$. 
\end{proof}

Proposition \ref{prop:3} shows that the Hamiltonian path construction with projectors $\Pi_j(\theta,\eta)$ has a frus\-tration-free ground space for all values of $\theta$, which can then in principle be tracked to reach the solution. The construction is further compatible with an adapted version of Theorem \ref{Prop:2}, using Protocol A presented in Section \ref{subsec_ancilla_assisted} verbatim as an inner loop. The remaining points to clarify are then:
\begin{enumerate}
    \item Selection of the $\ket{\eta_\ell}$, i.e.,~the basis directions amplified by $M_\ell(\theta)$, coinciding with the algorithm's initial state.
    \item Choice of the increments $d\theta$ for $\theta$, which should maintain the same strong overlap between the kernels of $H(\theta,\eta)$ and of $H(\theta+d\theta,\eta)$ as in the computational basis case. 
\end{enumerate}
The first point requires careful attention; in subsection \ref{app_basis_selection} we prove that a randomized selection is acceptable. The second point can be settled with an independent analysis, to which we return in subsection \ref{app_theta_increment}.

\subsubsection{Selecting the basis direction states $\ket{\eta_\ell}$ \label{app_basis_selection}}

Let us first elucidate which situations can be problematic, using the example of $H$ acting on $n$ \emph{qubits} and the deformation operator $M_\ell(\theta)$ defined by \eqref{eq:Mj_forqubits}. For small $\theta$, after normalization, $M_\ell(\theta)$ maps most of the Bloch sphere to a neighborhood of $\ket{+}$, while a small neighborhood of $\ket{-}$ is mapped to states away from $\ket{+}$. In particular, $\ket{-} \equiv \ket{-_{\theta}}$ remains fixed. This explains why using $\ket{++...+}$ as the initial state in the construction for classical constraint satisfaction problems in Section \ref{sec:2.1}, ensures good overlap with $M(\theta) \ket{\psi_{\rm s}}$ for any computational-basis solution $\ket{\psi_{\rm s}}$. It also indicates when this choice may fail: namely, when the actual solution $\ket{\psi_{\rm s}}$  lies in a small neighborhood of $\ket{-}$ for some qubit $\ell$. Indeed, in this case (and only in this case), $M_\ell(\theta)$ will not map the solution to a neighborhood of $\ket{+}_\ell$, so the initial state $\ket{\psi_0}=\ket{++...+}$ may be far from $M(\theta) \ket{\psi_{\rm s}}$.

In the latter case, rotating the local construction --- i.e.~replacing $\ket{+},\ket{-}$ in \eqref{eq:Mj_forqubits} by any sufficiently different orthonormal basis $\ket{\eta_\ell},\ket{\eta_\ell^\perp}$, and initializing the qubit in $\ket{\eta_\ell}$ --- would resolve the issue. This suggests that the problem might be easily solved, at least for separable solutions $\ket{\psi_{\rm s}}$, by selecting each $\ket{\eta_\ell}$ randomly. For entangled solutions, the situation may be less clear at first sight. The following results prove that the same strategy actually works in all cases.\\

We first consider the case where $H$ admits a separable ground state, $\ket{\psi_{\rm s}} = \otimes_\ell \ket{\psi_{{\rm s},\ell}}$. Since $M(\theta) = \otimes_\ell M_\ell(\theta)$, the corresponding ground state of $H(\theta,\eta)$ remains separable for all $\theta$.\\ 

\begin{proposition}\label{prop:4a}
Choose a unit vector $\ket{\eta_\ell} \in \mathcal{H}_\ell$ uniformly randomly for each $\ell$, define the deformation operator $M(\theta)$ according to \eqref{eq:genMj}, construct $H(\theta,\eta)$ as for Proposition \ref{prop:3}, and take $\underline{\theta} = \mathcal{O}(\tfrac{1}{\sqrt{b \log_2(b)}})$ where $b=\sum_{\ell=1}^n (d_\ell-1)$. Then, for any frustration-free Hamiltonian $H$ admitting a separable ground state, the state $\ket{\psi_0} = \otimes_\ell \ket{\eta_\ell}$ has order-1 fidelity with the corresponding separable ground state $\ket{\psi_{\rm s}(\underline{\theta})}$ of $H(\underline{\theta},\eta)$, with probability of order 1.
\end{proposition}
\begin{proof}
For the separable ground state $\ket{\psi_{\rm s}} = \otimes_\ell \ket{\psi_{{\rm s},\ell}}$, write $\ket{\psi_{{\rm s},\ell}(\theta)} =\frac{M_\ell(\theta) \ket{\psi_{{\rm s},\ell}}}{|M_\ell(\theta) \ket{\psi_{{\rm s},\ell}}|}$. Using \eqref{eq:genMj}, the fidelity with $\ket{\eta_\ell}$ on subsystem $\ell$ is given by:
\begin{equation}
    F_\ell(\theta) := |\langle \eta_\ell|\psi_{{\rm s},\ell}(\theta)\rangle|^2 \;=\; \frac{|\bra{\eta_\ell}M_\ell(\theta)\ket{\psi_{{\rm s},\ell}}|^2}{\bra{\psi_{{\rm s},\ell}}M_\ell(\theta)^\dagger M_\ell(\theta)\ket{\psi_{{\rm s},\ell}}} \;=\; \frac{f_\ell \,{\cos^2\tfrac{\theta}{2}}}{f_\ell \,{\cos^2\tfrac{\theta}{2}} + (1-f_\ell) {\sin^2\tfrac{\theta}{2}}} \; ,
\end{equation}
where $f_\ell = |\langle \eta_\ell|\psi_{{\rm s},\ell}\rangle|^2$ is the local fidelity between initial state $\ket{\eta_\ell}$ and final solution $\ket{\psi_{{\rm s},\ell}}$.
For a random guess, $f_\ell$ is typically about $1/d_\ell$, and $M_\ell(\theta)$ amplifies this to a value $F_\ell(\theta)$ that is significantly closer to 1 for $\theta \ll 1$.
The overall fidelity at a given $\theta$ is $\prod_\ell F_\ell(\theta)$. The angle $\theta$ needs to be adapted to the number of qubits $n$, to avoid an exponential decrease in the overall fidelity resulting from multiplying all the local fidelities as $n$ increases. When the $\ket{\eta_\ell}$ are chosen uniformly at random, Markov's inequality gives:
$$\Pr\left\{F_1(\theta)F_2(\theta)...F_n(\theta) \;<\; 2^{-C}\right\} = \Pr\left\{{\textstyle \sum_{\ell=1}^n} |\log_2 F_\ell(\theta)| > C\right\} \;\leq\; \frac{{\textstyle \sum_{\ell=1}^n} \mathbb{E}\{|\log_2 F_\ell(\theta)|\}}{C} \; , $$
for all $C>0$. For $\ket{\eta_\ell}$ chosen uniformly on the unit sphere in $\mathbb{C}^{d_\ell}$, the corresponding probability density for $f_\ell$ is $p_{f_\ell}(x) = (d_\ell-1)(1-x)^{d_\ell-2}$. An exact computation of the associated expectation is possible but somewhat lengthy. Instead, bounding $p_{f_\ell}(x) \leq (d_\ell-1)$ independently of $x$ and integrating by parts yields
\begin{equation}\label{eq:bound_unentangled}
    \mathbb{E}\{|\log_2 F_\ell(\theta)|\} \;\leq\; (d_\ell-1) \int_0^1 \log_2\left( 
\frac{x+(1-x)a(\theta)}{x}\right) \, dx
\;=\; (d_\ell-1) \frac{a(\theta)|\log_2(a(\theta))|}{1-a(\theta)} \; ,
\end{equation}
where $a(\theta) = {\tan^2\tfrac{\theta}{2}}$. We therefore obtain:
\begin{equation}\label{eq:14}    \Pr\left\{F_1(\theta)F_2(\theta)...F_n(\theta) \;<\; 2^{-C}\right\} \; \leq \; \frac{a(\theta)|\log_2(a(\theta))|}{1-a(\theta)}\, \frac{b}{C}\; . 
\end{equation}
For any fixed target fidelity $2^{-C}$ of order $1$, this failure probability can be bounded independently of the system parameters by taking $a(\theta) = \mathcal{O}(\tfrac{1}{b \log_2(b)})$. Since $a(\theta) \approx {\theta^2/4}$ for $\theta \ll 1$, this condition becomes $\underline{\theta} = \mathcal{O}(\tfrac{1}{\sqrt{b \log_2(b)}})$, as claimed.
\end{proof}

As long as the local dimensions $d_\ell$ are uniformly bounded, $b=\Theta(n)$ and the largest acceptable initial value of $\theta$ becomes $\underline{\theta} = \mathcal{O}(\tfrac{1}{\sqrt{n \log_2 (n)}})$. 
Compared with the canonical QZD solution for the classical combinatorial problem~\cite{zhang2026optimal}, this introduces an additional factor $\log_2(n)$, reflecting the fact that as $n$ increases, the probability that at least one random $\ket{\eta_\ell}$ is particularly poorly aligned with $\ket{\psi_{{\rm s},\ell}}$ increases, whereas for the classical problems the choice $\ket{\eta_\ell} = \ket{+}$ guarantees a decent basis (i.e., one ensuring that~$f_\ell = 1/2$) with certainty. 
However, we note that both scalings are only bounds; the relatively small difference between them could also be an artifact of our analysis.\\

We now show that the same strategy works when the ground state $\ket{\psi_{\rm s}}$ is entangled.

\begin{proposition}\label{prop:4b}
     The result of Proposition \ref{prop:4a} holds even if the ground state $\ket{\psi_{\rm s}}$ of the frustration-free $H$ is not separable.
\end{proposition}

\begin{proof}
    We again write $\ket{\psi_{\rm s}(\theta)}$ for the now non-separable ground state of $H(\theta,\eta)$.
    Although the overall fidelity can no longer be written as a product of independent overlaps for the individual subsystems, we can write it as a telescoping product:
    $$F(\theta) = \frac{|\langle \psi_0| M(\theta)|\psi_{\rm s}\rangle|^2}{\langle \psi_{\rm s}| M(\theta)^\dagger M(\theta)|\psi_{\rm s}\rangle} \; = \; \frac{Z_n}{Z_0} = \prod_{\ell=1}^n \frac{Z_\ell}{Z_{\ell-1}} \; .$$
    Here $Z_\ell = \bra{\psi_{\rm s}}M(\theta)^{\dagger} \Phi_\ell M(\theta)\ket{\psi_{\rm s}}$ is related to the fidelity between initial state and $\ket{\psi_{\rm s}(\theta)}$, for the first $\ell$ subsystems, with $\Phi_\ell = \Big(\otimes_{i\leq \ell} \ket{\eta_i}\bra{\eta_i} \Big) \otimes \mathbf{I}_{>\ell} \; ,$ 
    where $\mathbf I_{<\ell}$ and $\mathbf I_{>\ell}$ denote the identity operators on subsystems $1,\ldots,\ell-1$ and $\ell+1,\ldots,n$, respectively. We shall show that the individual factors for given $\ell$, $F'_\ell(\theta) := \frac{Z_\ell}{Z_{\ell-1}}$ play a role similar to $F_\ell(\theta)$ for the separable case.

    Since $M_\ell(\theta) \ket{\eta_\ell} = \sqrt{2}\cos\tfrac{\theta}{2}\, \ket{\eta_\ell}$, we can equivalently write
    \begin{equation}\label{eq:Zldef}
    Z_\ell \;=\; 2^\ell\, \cos^{2\ell}(\tfrac{\theta}{2})\;\; \bra{\psi_{\rm s}} \Big(\otimes_{i\leq \ell} \ket{\eta_i}\bra{\eta_i} \Big)\; \otimes \Big(\otimes_{i>\ell} M_i(\theta)^2 \Big)\;\ket{\psi_{\rm s}}\; . 
    \end{equation}
    For a final reformulation, we introduce $K_\ell = \Big(\otimes_{i<\ell} \ket{\eta_i}\bra{\eta_i} \Big)\;\otimes \mathbf{I}_\ell \otimes \; \Big(\otimes_{i>\ell} M_i(\theta) \Big)$ and $P_\ell = \mathbf{I}_{<\ell} \otimes \ket{\eta_\ell}\bra{\eta_\ell} \otimes \mathbf{I}_{>\ell}$, which factorize the operator in \eqref{eq:Zldef} by singling out subsystem $\ell$. Using
    $$\mathbf{I}_{<\ell} \otimes M_\ell(\theta) \otimes \mathbf{I}_{>\ell} = \sqrt{2} \left(\, {\cos\tfrac{\theta}{2}} P_\ell + {\sin\tfrac{\theta}{2}}(\mathbf{I}-P_\ell)\, \right), \;$$
    we get:
    \begin{eqnarray*}
        Z_\ell = 2^\ell \, \cos^{2\ell}(\tfrac{\theta}{2})\;\bra{\psi_{\rm s}} K_\ell P_\ell K_\ell \ket{\psi_{\rm s}} \quad \text{and} \quad 
        Z_{\ell-1} &=& 2^\ell \, \cos^{2\ell}(\tfrac{\theta}{2})\; \bra{\psi_{\rm s}} K_\ell \Big(P_\ell + a(\theta) (\mathbf{I}-P_\ell)\Big)K_\ell \ket{\psi_{\rm s}}\; ,
    \end{eqnarray*}
where $a(\theta)=\tan^2\tfrac{\theta}{2}$ as in the proof of Proposition~\ref{prop:4a}.
    
We therefore find that, similarly to the separable case,
$$F'_\ell(\theta) \;=\; \frac{f'_\ell}{f'_\ell + (1-f'_\ell)\; a(\theta)}\; ,$$
where now $f'_\ell = \tfrac{\bra{\psi_{\rm s}} K_\ell P_\ell K_\ell \ket{\psi_{\rm s}}}{\bra{\psi_{\rm s}} K_\ell^2 \ket{\psi_{\rm s}}}$ plays the role of $f_\ell$. The factor $f'_\ell$ still evaluates the local fidelity between the initial state $\ket{\eta_\ell}$ and the final solution $\ket{\psi_{\rm s}}$, but does so now while simultaneously applying $K_\ell$ to the other subsystems of the entangled solution state. Just as in the separable case, it remains to upper-bound each term in
\begin{equation}\label{eq:Fjprime}
\mathbb{E}\left\{{\textstyle \sum_{\ell=1}^n} |\log_2 F'_\ell(\theta)|\right\} = {\textstyle\sum_{\ell=1}^n} \mathbb{E}\{|\log_2 F'_\ell(\theta)|\} \; = \sum_{\ell=1}^n \; \mathbb{E} \left\{ \log_2\left(\frac{f'_\ell+(1-f'_\ell)a(\theta)}{f'_\ell}\right) \right\} \;\; ,\end{equation}
where the first equality follows from linearity of the expectation and does not require the $F'_\ell(\theta)$ to be independent.

To bound the $\ell$-th term, we fix $K_\ell$ and consider $\ket{\eta_\ell}$ to be chosen randomly. Define the positive operator on subsystem $\ell$ by tracing out all other subsystems:
$$\sigma_\ell \;=\; \text{tr}_{\setminus \ell}\Big(K_\ell \ket{\psi_s}\bra{\psi_s}K_\ell\Big) \;=\; \sum_{q=1}^{d_\ell} \lambda^\ell_q \ket{v ^\ell_q}\bra{v^\ell_q} \; .$$
The second equality is the spectral decomposition of $\sigma_\ell$, with all $\lambda^\ell_q \geq 0$. Then
$$f'_\ell = \frac{\bra{\eta_\ell} \sigma_\ell \ket{\eta_\ell}}{\text{tr}(\sigma_\ell)} \; = \; \sum_{q=1}^{d_\ell} c^\ell_q \;  |\langle \eta_\ell|v^\ell_q\rangle|^2 \quad , \quad c^{\ell}_q = \frac{\lambda^\ell_q}{\sum_{q=1}^{d_\ell}\lambda^\ell_q} \; .$$
The function $g(x)=\log_2\left(\frac{x+(1-x)a(\theta)}{x}\right)$ is convex, so Jensen's inequality gives
$$g(f'_\ell) \leq \sum_{q=1}^{d_\ell} c^\ell_q \;  g\left(|\langle \eta_\ell|v^\ell_q\rangle|^2\right) \, .$$
This implies that in \eqref{eq:Fjprime},
$$\mathbb{E} \left\{ \log_2\left(\frac{f'_\ell+(1-f'_\ell)a(\theta)}{f'_\ell}\right) \right\} \leq \mathbb{E}\left\{ \sum_{q=1}^{d_\ell} c^\ell_q \;  g\left(|\langle \eta_\ell|v^\ell_q\rangle|^2\right)\right\} = \sum_{q=1}^{d_\ell} \; c^\ell_q \;\mathbb{E}\left\{ g\left(|\langle \eta_\ell|v^\ell_q\rangle|^2\right)\right\} \; .$$
Taking the expectation over $\ket{\eta_\ell}$ and using the same bound, Eq. \eqref{eq:bound_unentangled}, as used in the proof of Proposition \ref{prop:4a}, 
which holds for any fixed $\ket{v^{\ell}_q}$, gives:
$$\mathbb{E}\{|\log_2 F'_\ell(\theta)|\} \leq  (d_\ell-1)\frac{a(\theta)|\log_2(a(\theta))|}{1-a(\theta)} \sum_{q=1}^{d_\ell} c^\ell_q\; =\; (d_\ell-1)\frac{a(\theta)|\log_2(a(\theta))|}{1-a(\theta)} \; .$$
Since this bound is independent of $K_\ell$, taking the expectation over $K_\ell$ leaves it unchanged.
We thus recover exactly the same bound as in the proof of Proposition
\ref{prop:4a}, i.e., \eqref{eq:14}, and the remainder of the argument is then identical.
\end{proof}

\subsubsection{Incrementing $\theta$ \label{app_theta_increment}}

We now consider the second issue of the generalization, mentioned previously in Section \ref{app:generalize}, namely the determination of the increments $d\theta$ to ensure a sufficiently large overlap between the kernels of $H(\theta,\eta)$ and $H(\theta+d\theta,\eta)$. We derive the following bound.\vspace{2mm}

\begin{proposition}\label{prop:thetaIncr}
In the setting defined with the deformation operators $M_\ell(\theta)$, consider the product 
$$P_S = \prod_{t=0}^{T-1} \; |\langle\psi_{\rm s}(\theta_t) |\psi_{\rm s}(\theta_{t+1})\rangle|^2 \;$$ 
of overlaps between consecutive ground states $\ket{\psi_{\rm s}(\theta)}$ of the frustration-free Hamiltonians $H(\theta,\eta)$, where $\theta_t = \underline{\theta} + t\, d\theta$, and $T \simeq \frac{\pi/2-\underline{\theta}}{d\theta}$ is chosen such that $\theta_{T} \simeq \pi/2$. For 
$$d\theta = \mathcal{O}\left( \underline{\theta}^2/n^2\right) \; ,$$ 
the product $P_S$ is of order $1$ for any $H$ and any choices of the $\ket{\eta_\ell}$.   
\end{proposition}
\begin{proof}
    Consider $\ket{\psi_{\rm s}(\theta)} = \tfrac{M(\theta)\ket{\psi_{\rm s}}}{\sqrt{\bra{\psi_{\rm s}}M(\theta)^\dagger M(\theta)\ket{\psi_{\rm s}}}}$ the ground state to be tracked as a function of $\theta$. We first write its derivative with respect to $\theta$ (dropping the subscript index ${\rm s}$, since the analysis is valid for any $\ket{\psi}$):
    $$\tfrac{d}{d\theta} \ket{\psi(\theta)} = \Big(B(\theta)- \bra{\psi(\theta)} B(\theta) \ket{\psi(\theta)} \Big) \;  \ket{\psi(\theta)} \; ,$$
    where
    $B(\theta) \;=\; \sum_{\ell=1}^n \mathbf{I}_{<\ell} \otimes (\tfrac{dM_\ell}{d\theta}M_\ell^{-1}) \otimes \mathbf{I}_{> \ell}\; .$ Using \eqref{eq:genMj}, and dropping a scalar multiple of the identity which cancels in $B-\langle B \rangle$, we may write
    $$B(\theta) \;=\; \frac{1}{\sin(\theta)} \; \sum_{\ell=1}^n \mathbf{I}_{<\ell} \otimes (\mathbf{I}_\ell-\ket{\eta_\ell}\bra{\eta_\ell}) \otimes \mathbf{I}_{>\ell} \; .$$
    Observing that $B$ is proportional to a sum of $n$ projectors, we can bound
    $$\Vert \tfrac{d}{d\theta} \ket{\psi(\theta)}\Vert \;\leq\; \Vert B(\theta)\Vert \;\leq\;  \frac{n}{\sin(\theta)} \; .$$
    Since this is a decreasing function of $\theta$ over $[0,\pi/2]$, for $d\theta>0$ the angle between $\ket{\psi(\theta)}$ and $\ket{\psi(\theta+d\theta)}$ is at most $d\theta \frac{n}{\sin(\theta)} \leq d\theta \frac{n}{\sin(\underline{\theta})}$, such that
    $|\bra{\psi(\theta)}\psi(\theta+d\theta)\rangle| \geq 1 - \tfrac{1}{2}\left(\frac{d\theta \, n}{\sin(\underline{\theta})}\right)^2$. The product $P_S$ is then bounded away from zero, provided that
    $$ T \; \left(\frac{d\theta \, n}{\sin(\underline{\theta})}\right)^2 = \mathcal{O}(1) \; ,$$
    which, since $T=\Theta(1/d\theta)$, requires $d\theta = \mathcal{O}\left(\frac{\sin^2(\underline{\theta})}{n^2}\right) = \mathcal{O}(\underline{\theta}^2/n^2)$ as claimed. 
\end{proof}

Note that the above result does not require taking expectations over the states $\ket{\eta_\ell}$: it therefore holds for \emph{any} random choices of $\ket{\eta_\ell}$.

\subsubsection{Proof of Theorem \ref{prop:6} \label{app_thm3prf}}

We now have all the elements to generalize Theorem \ref{Prop:2} to the case of general $\Pi_j$, thus proving Theorem \ref{prop:6}.\\

\begin{proof}
We can split the proof into two parts.
    \begin{itemize}
    \item[-] If in the inner loop, at every $\theta$, the coherence between $\ket{\psi_{\rm s}(\theta)}$ and its orthogonal complement is completely removed, i.e.,~applying Protocol A infinitely many times at every $\theta$, then the resulting fidelity with the solution would be
    $f_T \geq f_0 \, \prod_{t=0}^{T-1}\; \delta_t$, where $\delta_t :=
    |\langle \psi_{\rm s}(\theta_t) | \psi_{\rm s}(\theta_{t+1})\rangle|^2$. 
    Proposition \ref{prop:4a} establishes that $f_0$ is of order 1 with probability of order 1, and Proposition \ref{prop:thetaIncr} establishes that the overlap is of order 1 as long as $d\theta = \mathcal{O}\left( \tfrac{1}{n^2\, b\, \log_2 b}\right)$, making $f_T$ of order 1. It remains only to check how many finite iterations of Protocol A would approximate this situation sufficiently well.
    
    \item[-] For this second part, we can repeat the proof of Proposition 1 in Ref.~\cite{zhang2026optimal}, which applies beyond classical combinatorial problems. This proposition established that if we take $\rho_t$ with fidelity $\bra{\psi_{\rm s}(\theta_t)} \rho_t \ket{\psi_{\rm s}(\theta_t)} = f_t$ to the solution $\ket{\psi_{\rm s}(\theta_t)}$ at $\theta_t$, and we generate $\rho_{t+1}$ by decreasing its coherences with respect to $\ket{\psi_{\rm s}(\theta_t)}$ by a factor $\gamma$, then 
    $$f_{t+1} = \bra{\psi_s(\theta_{t+1})} \rho_{t+1} \ket{\psi_s(\theta_{t+1})} \; \geq \; f_t \delta_t - 2\gamma \sqrt{\delta_t-\delta_t^2} \; .$$
    (Note that for $\gamma = 0$, the simple product $f_T \geq f_0 \, \prod_{t=0}^{T-1}\; \delta_t$ from the previous item is retrieved.) Over the time interval $(0,T)$, this inequality integrates to $f_T \;\geq\; \delta^T f_0 - 2 \gamma \frac{1-\delta^T}{1-\delta}\sqrt{\delta-\delta^2}$, with $\delta$ a uniform bound on the $\delta_t$. Using $\frac{1-\delta^T}{1-\delta} \leq T$, and $\sqrt{\delta} = |\bra{\psi_{\rm s}(\theta)}\psi_{\rm s}(\theta+d\theta)\rangle| \geq 1 - \tfrac{1}{2}\left(\frac{d\theta \, n}{\sin(\underline{\theta})}\right)^2$ from the proof of Proposition \ref{prop:thetaIncr} to deduce $\sqrt{\delta-\delta^2} \leq \frac{d\theta\, n}{\sin(\underline{\theta})}$, with $T$ of order $1/d\theta$, we then obtain $$f_T \;\geq\; \delta^T f_0 - \mathcal{O}(\gamma n/\underline{\theta})\; . $$
    The first term is of order 1, as noted previously. Choosing $\gamma = c\, \underline{\theta}/n$ with $c>0$ a sufficiently small constant that is independent of the problem parameters, will then ensure that 
    $f_T$ remains of order 1. Writing $\gamma=(\tfrac{1}{2})^r$ leads to the number of runs $r$ of Protocol A which we impose in point (iii) of Theorem \ref{prop:6}.
    \end{itemize}   
    With this analysis, all the parameters have been set to values that make the algorithm work successfully, which concludes the proof.
\end{proof}

\section{About monotonicity of the gap $\Delta(\theta)$}\label{sec:app_monotonicity}

The minimal gap $\min_{\theta}\Delta(\theta)$ of the Hamiltonian $H(\theta)$ constitutes the bottleneck for the QZD runtime, governing its scaling and scheduling, much like in quantum annealing (QA). The precise value of the gap of $H(\theta)$ remains open.\\

\noindent For classical problems,  with $H$ diagonal in the computational basis, the gap appears to increase monotonically with $\theta$. Hence, unlike in QA, the critical point corresponds to the minimal $\underline{\theta}$ that is chosen to start the protocol. We have not yet been able to prove this observation, but it is supported by the following arguments.
\begin{itemize}
    \item In all numerical experiments performed in Section \ref{sec:3} and in additional experiments not shown here for brevity, we have checked and confirmed that the gap indeed always increases with $\theta$.
    \item By construction, the operator $M(\theta)$ is invertible (see Section \ref{sec:2.2}); hence the gap cannot fully close for any value of $\theta>0$.
    \item For the paradigmatic example of 3-SAT, in many cases the gap closes as $\theta$ tends to 0, as is formally proven below.
\end{itemize}
These arguments suggest that, at least near $\theta=0$, the gap is expected to increase monotonically.

\begin{proposition}
    Consider the set of projectors $\Pi_j(\theta)$ as defined by the example in \eqref{eq:rank2compex} for a classical combinatorial problem. When the $\Pi_j$ are rank-one projectors on the qubit set $S_j$, this matches the generalized definition of Section \ref{sec:2.2}. Using \eqref{eq: theta_basisb}, these $\Pi_j(\theta)$ naturally and continuously extend to $\theta=0$. For 3-SAT, the ground space of the corresponding $H(\theta)$ at $\theta=0$ has strictly larger dimension than at $\theta>0$, at least for instances where: \newline
    (a) each clause contains 3 literals and there are at most $\frac{n(n+1)}{2}$ satisfying assignments; \newline 
    (b) or, at least one variable $x_i$ occurs positively in some clause $C_a$ and negated in some clause $C_b$, while no clause avoiding $x_i$ has its support in $\text{supp}(C_a) \cup \text{supp}(C_b)$.
\end{proposition}
\begin{proof}
    When $\Pi_j = \otimes_\ell \ket{x_\ell}\bra{x_\ell}$ with $x_\ell \in \{0,1\}$, our generalized definition yields $\Pi_j(\theta) = \otimes_\ell \ket{\bar{x}^\perp_{\ell\,\theta}}\bra{\bar{x}^\perp_{\ell\,\theta}}$ with e.g.~$\ket{\bar{0}^\perp_{\theta}} = \ket{1^\perp_\theta}$, precisely as in Section \ref{ssec:classicalH}. These projectors are continuous for all $\theta$.

    Proposition \ref{prop:3} has established that the ground space of $H(\theta)$ for $\theta>0$ has the same dimension as that at $\theta=\pi/2$, i.e., for 3-SAT, the ground space at any $\theta$ has dimension equal to the number of solutions. Thus, it remains only to compare the situation at $\theta=0$ to the number of 3-SAT solutions. At $\theta=0$, the projectors $\Pi_j$ and hence the ground space $\mathcal{G}_0$ are totally uninformative of the signs attributed to the literals in the clauses: instead, they only reflect the hypergraph of the variables involved in each clause. Hence, $\text{dim} (\mathcal{G}_0)$ stays invariant if we change some signs in the clauses. Furthermore, the map $(\ket{0},\ket{1} ) \leftrightarrow (\ket{-},\ket{+})$ directly shows that $\text{dim} (\mathcal{G}_0)$ equals the number of solutions of the 3-SAT instance where, in each clause, we put all the literals in positive form. For example:
$$ C_1 = x_1\lor x_2\lor x_3; \quad C_2 = x_2 \lor x_4 \lor x_5 \quad ; \;\; ... \; .$$ 
We then have the following arguments.\vspace{3mm}
    
(a) To falsify a formula where all the literals are in positive form, we must set at least 3 bits to 0. Hence, $\text{dim} (\mathcal{G}_0) \geq 1 + n + \tfrac{n(n-1)}{2}$, the number of ways to set less than 3 bits to 0. If this is larger than the number of 3-SAT solutions in the original formula, then the gap closes at $\theta=0$.\vspace{3mm}
    
(b) We can obtain an all-positive formula in two steps. 

First, in all the clauses and for all $r \neq i$, replace $\neg x_r$ by $x_r$, but leave $x_r$ untouched. This operation can only increase the number of satisfying bitstrings. Indeed, consider its effect on two assignments that differ only on variable $x_\ell$, $\ell \neq i$: if both were forbidden before the replacement, then the assignment with $x_\ell=1$ may become acceptable afterwards; if both were accepted before the replacement, then switching $x_\ell$ falsified no clause, so both stay acceptable; if only $x_\ell=1$ was acceptable, then it stays so; and if only $x_\ell=0$ was acceptable, then after replacement at least taking $x_\ell=1$ is acceptable.

Second, we also replace each occurrence of $\neg x_i$ by $x_i$ in the clauses, while leaving $x_i$ untouched. Just as in the first step, this can only increase the number of satisfying bitstrings. The proof concludes by showing that, under the stated assumptions, the number of acceptable bitstrings \emph{strictly} increases under this second operation. Indeed, consider the pair of assignments:
$$x_i \in \{0,1\} \quad ; \quad x_r=0 \text{ for all other } r \in \text{supp}(C_a) \cup \text{supp}(C_b) \quad ; \quad  x_r=1 \text{ for all remaining $r$.}$$ 
These bitstrings were both forbidden before replacing $\neg x_i$ by $x_i$ in the clauses, since with all other literals set positive, $x_i=0$ falsified $C_a$ while $x_i=1$ falsified $C_b$. After replacement, setting $x_i=1$ satisfies both $C_a$ and $C_b$, while all the other clauses are satisfied thanks to the bits outside of $\text{supp}(C_a) \cup \text{supp}(C_b)$.
\end{proof}

On this basis, we can formulate the following conjectures, which would validate the gap at $\theta=\underline{\theta}$ as the primary bottleneck of the algorithm.\\

\noindent \emph{Conjecture 1  [strong monotonicity]:} When the $\Pi_j$ are all diagonal in the computational basis, the gap $\Delta(\theta)$ of $H(\theta)$ monotonically increases for $\theta \in (0,\pi/2]$. \hfill $\square$
\\

\noindent \emph{Conjecture 2  [weak monotonicity]:} When the $\Pi_j$ are all diagonal in the computational basis, the gap $\Delta(\theta)$ of $H(\theta)$ monotonically increases for $\theta \in (0,\theta^*]$ for some $\theta^*>\underline{\theta}$, and remains lower-bounded by $\Delta(\theta^*)$ for all $\theta > \theta^*$. \hfill $\square$\\[3mm]

\noindent For general frustration-free Hamiltonians, the situation is not as clear. The evolution of $\Delta(\theta)$ could depend strongly on the choices of the states $\ket{\eta_\ell}$ to construct $H(\theta,\eta)$, which we currently take at random. The variety of possible problem settings is also much wider.
\begin{itemize}
    \item On the positive side, there may be more non-trivial situations where the gap does not close as $\theta \rightarrow 0$.
    \item Related to this point, it is relatively easy to generate low-dimensional examples where the gap does not monotonically increase with $\theta$, for example, where one can observe values $\Delta(0^+) > \Delta(\pi/2)$. 
    Unfortunately, this means that, unlike what was conjectured for the classical constraint satisfaction problems above, the minimal value of $\Delta(\theta)$ is not necessarily located at $\theta=\underline{\theta}$. In this situation, the gap must be investigated a priori as a function of $\theta$, just as is done for the standard QA Hamiltonian. A random or informed choice of the $\ket{\eta_\ell}$ may help mitigate such effects. 
\end{itemize}
\end{document}